\documentclass[%
 reprint,
floatfix,
superscriptaddress,
showpacs,preprintnumbers,
 amsmath,amssymb,
 aps,
pra,
]{revtex4-2}
\usepackage{comment}
\DeclareUnicodeCharacter{2212}{-}
\usepackage{xcolor}
\usepackage{booktabs}
\usepackage{times}
\usepackage{amssymb}
\usepackage{dsfont}
\usepackage{physics}
\usepackage{graphicx}
\usepackage{dcolumn}
\usepackage{bm}
\usepackage{epstopdf}
\usepackage{float}
\usepackage[colorlinks]{hyperref}
\hypersetup{colorlinks = true,
linkcolor = blue,
filecolor = blue,
urlcolor = blue,
citecolor = blue}

\colorlet{changes}{black}
\DeclareRobustCommand{\new}[1]{{\color{changes}#1}}
\newenvironment{newtext}{\color{changes}}{}

\usepackage{multirow}
 \begin{document}

\title{How topological are the surface states of UTe$_2$? }

\author{Igor de Melo Froldi}
\email{igor.demelofroldi@ipht.fr}
\affiliation{Universit\'{e} Paris-Saclay, Institut de Physique Th\'eorique,  CEA, CNRS, F-91191 Gif-sur-Yvette, France}
\affiliation{Instituto de F{\'i}sica, Universidade Federal de Goi{\'a}s, 74.690-900, Goi{\^a}nia-GO, Brazil}

\author{Adeline Cr\'{e}pieux}
\affiliation{Aix Marseille Univ, Universit\'{e} de Toulon, CNRS, CPT, Marseille, France}

\author{Emile Pangburn}
\affiliation{Universit\'{e} Paris-Saclay, Institut de Physique Th\'eorique,  CEA, CNRS, F-91191 Gif-sur-Yvette, France}

\author{Catherine P\'{e}pin}
\affiliation{Universit\'{e} Paris-Saclay, Institut de Physique Th\'eorique,  CEA, CNRS, F-91191 Gif-sur-Yvette, France}

\author{Hermann Freire}
\affiliation{Instituto de F{\'i}sica, Universidade Federal de Goi{\'a}s, 74.690-900, Goi{\^a}nia-GO, Brazil}

\author{Cristina Bena}
\affiliation{Universit\'{e} Paris-Saclay, Institut de Physique Th\'eorique,  CEA, CNRS, F-91191 Gif-sur-Yvette, France}

\begin{abstract}
The heavy-fermion superconductor UTe\(_2\) is a leading candidate for intrinsic spin-triplet, odd-parity superconductivity, and scanning tunneling microscopy has revealed surface states in this material. Here, we investigate the topological character of these states on the three high-symmetry surfaces and on the natural cleavage plane (011) for all odd-parity pairings allowed by crystal symmetry. We identify three groups of surface states and determine which topological invariant, if any, protects each. The first group consists of Kramers pairs of Majorana modes protected by time-reversal symmetry alone. For every pairing state, these modes appear only on the (011) surface, at time-reversal-invariant momenta. The states in the second group are protected by the mirror and rotation symmetries of the crystal and depend on the detailed shape of the gap. The third group includes the states that give rise to the scattering wave vectors observed in recent quasiparticle interference experiments (QPI) \cite{wang2025odd}. These states are protected only by an approximate spin-rotation symmetry, and they do not have Majorana character. Besides, when this symmetry is broken, as expected in the real material, these states acquire a small gap, and we, therefore, denote them as {\it quasi-topological}.  \end{abstract}

\maketitle

\section{Introduction}\label{sec:Intro}

\begin{newtext}
Topological superconductors are of particular interest because they can host Majorana modes on their surfaces: zero-energy excitations that are their own antiparticles and are protected by the topology of the superconducting state~\cite{PhysRevB.78.195125,RevModPhys.88.035005,PhysRevLett.105.097001,PhysRevB.81.220504,doi:10.1143/JPSJ.81.011013}.
Most proposals to realize these modes involve combining a conventional superconductor with a material with strong spin-orbit coupling or magnetism~\cite{fu2008superconducting,lutchyn2010majorana,oreg2010helical,nadjperge2013proposal}.
The possibility of finding them in an intrinsic odd-parity, spin-triplet superconductor is therefore particularly appealing.

Uranium ditelluride, UTe$_2$, is one of the most promising candidates for such a superconductor~\cite{ran2019nearly,aoki2019unconventional}.
It becomes superconducting below $T_c\approx 2$~K and displays remarkable properties in magnetic fields: its upper critical fields far exceed the Pauli limit, and superconductivity can even be enhanced by an applied field~\cite{ran2019nearly,aoki2019unconventional,ran2019extreme}.
Knight-shift~\cite{doi:10.7566/JPSJ.88.113703,matsumura2023knight,matsumura2025knight} and Josephson-coupling~\cite{li2025odd} measurements support odd-parity, spin-triplet pairing, while ultrasound experiments point to a single-component order parameter~\cite{theuss2024single}.
Four pairing states are compatible with these observations and the crystal symmetry: $A_u$, $B_{1u}$, $B_{2u}$ and $B_{3u}$.
Distinguishing between them remains difficult, as even the structure of the superconducting gap is still debated.
Thermal transport measurements have been interpreted as evidence for a full gap~\cite{suetsugu2024fully}, point nodes~\cite{hayes2025nodal}, or a strongly anisotropic gap with pseudo-nodes~\cite{hosoi2026pseudo}.

An important clue comes from scanning tunneling microscopy experiments on the natural cleavage plane (011) of UTe$_2$~\cite{wang2025odd}; see also Refs.~\cite{aishwarya2023cdw,gu2023pdw,aishwarya2026visualizing,gu2025pair}.
Of the six characteristic scattering wave vectors observed in quasiparticle interference measurements, one, $\mathbf{q}_1$, appears only below the superconducting transition.
In an earlier work, we showed that it can be explained by scattering between surface states of the $B_{3u}$ phase~\cite{QPI}, lending support to the identification of this pairing state in experiments~\cite{wang2025odd}. Independent calculations of the QPI patterns also favor
$B_{3u}$ pairing, attributing the enhanced scattering at
$\mathbf{q}_1$ and $\mathbf{q}_5$ {(to be defined later in this work)} to quasiparticle scattering
between symmetry-imposed bulk nodes~\cite{pttl-8m71,zhu2026topological}.

{However, the nature of these surface states, their topology, and whether they can be identified as Majorana modes are still open questions.}
In odd-parity superconductors, the shape and location of the Fermi surface provide important clues about the topology of the superconducting state~\cite{PhysRevLett.105.097001,PhysRevB.81.220504,PhysRevLett.123.217001}.
The open, nearly cylindrical Fermi surfaces of UTe$_2$~\cite{PhysRevLett.123.217002,doi:10.7566/JPSJ.91.083704,eaton2024quasi,PhysRevLett.132.266503} do not guarantee a nontrivial three-dimensional topology.
Nevertheless, even when the three-dimensional winding number vanishes or is undefined, surface states can be protected by topological invariants associated with particular lines or planes of the Brillouin zone.
Their existence may depend on time-reversal symmetry, mirror and rotation symmetries of the crystal~\cite{PhysRevB.107.144517,PhysRevLett.111.087002,PhysRevB.90.165114}, or even on symmetries that are only approximately realized in the material.
Previous theoretical studies have predicted different types of surface states~\cite{PhysRevB.107.144517,NodalSCDanish}, and it remains unclear which of their properties are universal and which depend on the details of the model.

Here, we answer these questions systematically.
We compute the zero-energy surface spectral functions of all four odd-parity pairing states, on the three high-symmetry surfaces and on the cleavage plane (011).
We use a tight-binding model of the uranium and tellurium bands, with the parameters of Refs.~\cite{QPI,wang2025odd}, fitted to the measured quasi-two-dimensional Fermi surface~\cite{eaton2024quasi,PhysRevLett.132.266503}.
We vary the momentum dependence of the gap by mixing two families of lattice harmonics, and for every zero-energy surface state we compute the invariant that protects it, if any.

The zero-energy surface states fall into three groups.
The first are Kramers pairs of Majorana zero modes at the time-reversal-invariant momenta of the (011) surface.
They appear only on this surface, for every pairing state and both gap shapes, and time-reversal symmetry alone protects them.
The normal state fixes their existence; however, they do not distinguish between pairing states.
The second group consists of flat bands and Dirac cones protected by the mirror and rotation symmetries of the crystal.
They depend on the shape of the gap, and changing its harmonic content drives topological transitions on several surfaces.
The third group is protected only by a spin-rotation symmetry, which is exact only if spin-orbit coupling and one component of the gap vanish.
For $B_{3u}$ pairing, this group includes the (011) surface states separated by $\mathbf{q}_1$.
A weak perturbation that breaks this symmetry gaps these states proportionally, so they stay close to zero energy. They are therefore not strictly topological but {\it quasi-topological}: they lie close to a topological phase.

Protection and Majorana character are, however, independent.
Away from the time-reversal-invariant momenta, the particle--hole partner of a zero-energy state at $\mathbf{k}$ sits at $-\mathbf{k}$, so the state is not a Majorana mode in the strict sense.
It can still be its own antiparticle up to a mirror reflection, on lines where a surface mirror brings $-\mathbf{k}$ back onto $\mathbf{k}$: the mirror-protected flat bands of the high-symmetry surfaces are such Majorana flat bands~\cite{PhysRevB.83.224511,PhysRevB.84.060504}.
Elsewhere, zero-energy states are ordinary Bogoliubov quasiparticles, even when they are protected: this is the case for the flat bands of $B_{1u}$ and $B_{2u}$ on the (011) surface, and for the $B_{3u}$ states separated by $\mathbf{q}_1$.
In the cleavage plane, the strict Majorana modes are thus common to all pairing states, whereas the states that single out $B_{3u}$ pairing are neither strictly topological nor Majorana.

The paper is organized as follows.
Section~\ref{sec:Model} introduces the model, Sec.~\ref{sec:TopologicalInvariants} the topological invariants, and Sec.~\ref{sec:SpectralFunction} the calculation of the surface spectral function.
Section~\ref{Results} presents the results for each pairing state, and Sec.~\ref{sec:STM} relates them to STM experiments.
Section~\ref{sec:Conclusion} summarizes our conclusions.
\end{newtext}

\section{Model}\label{sec:Model}

At ambient pressure, UTe$_2$ crystallizes in a body-centered orthorhombic structure with space group \textit{Immm} and corresponding point group $D_{2h}$. \new{Quantum oscillations show a compensated Fermi surface made of electron- and hole-like quasi-two-dimensional sheets, which form cylinders open along $k_z$}~\cite{doi:10.7566/JPSJ.91.083704,eaton2024quasi,PhysRevLett.132.266503}\new{. The dispersion along $k_z$ is therefore weak, although the cylinders are strongly corrugated and not strictly two-dimensional.} 

\begin{table*}[t]
\centering
\caption{Tight-binding parameters in eV.}
\small
\begin{tabular}{|c|c|c|c|c|c|c|c|c|c|c|c|c|}
\hline
$\mu_U$
& $\Delta_U$
& $t_U$
& $t_U'$
& $t_{ch,U}$
& $t_{ch,U}'$
& $t_{z,U}$
& $\mu_{Te}$
& $\Delta_{Te}$
& $t_{Te}$
& $t_{ch,Te}$
& $t_{z,Te}$
& $\delta$ \\
\hline
$-0.355$ & $0.38$ & $0.17$ & $0.08$
& $0.015$ & $0.01$ & $-0.0375$
& $-2.25$ & $-1.4$ & $-1.5$
& $0$ & $-0.05$ & $0.13$ \\
\hline
\end{tabular}
\label{table:TBParams}
\end{table*}
\new{To describe this Fermi surface, we use a tight-binding model with two orbitals and two sublattices: a U-$6d$ sector that disperses mainly along $a$, and a Te-$5p$ sector that disperses mainly along $b$~\cite{PhysRevLett.124.076401,kang2022orbital}. The hybridization of these two quasi-one-dimensional sectors produces the electron- and hole-like sheets. We use the orbital--sublattice basis} 
$
\psi_{\mathbf{k}} =  (c_{\mathbf{k},\mathrm{U}_1} \,\, c_{\mathbf{k},\mathrm{U}_2} \,\,
c_{\mathbf{k},\mathrm{Te}_1} \,\, c_{\mathbf{k},\mathrm{Te}_2} )^T$,  where each component is a spinor in spin-space $c_{\mathbf{k},\alpha}= ( c_{\mathbf{k},\alpha,\uparrow} \,\,\, c_{\mathbf{k},\alpha,\downarrow})^T$, $\alpha\in\{\text{U}_1,\text{U}_2,\text{Te}_1,\text{Te}_2\}$. \new{The normal-state Hamiltonian is}
\begin{align}
    H_{0} = \sum_{\mathbf{k}} \psi^{\dagger}_{\mathbf{k}} \mathcal{H}_{0}(\mathbf{k}) \psi_{\mathbf{k}},
\end{align}
where
\begin{align}\label{NormalState}
    \mathcal{H}_{0} (\mathbf{k}) &= \begin{pmatrix}
    \mathcal{H}_{\mathrm{U}}(\mathbf{k}) \otimes \sigma_0 & \mathcal{H}_{\delta}\otimes \sigma_0 \\
    \mathcal{H}_{\delta}^{\dagger}\otimes \sigma_0 & \mathcal{H}_{\mathrm{Te}}(\mathbf{k})\otimes \sigma_0 
\end{pmatrix}.
\end{align}
The diagonal terms are
\begin{align}
    \mathcal{H}_{\alpha} =& \varepsilon_{\alpha}(\mathbf{k}) \rho_0 + \text{Re}(f_\alpha(\mathbf{k})) \rho_{x} - 
    \text{Im}(f_\alpha(\mathbf{k})) \rho_y,
\end{align}
where $\rho_{x,y,z}$ are Pauli matrices acting in the sublattice
space and $\rho_0$ is the identity matrix, while
$\sigma_{x,y,z}$ and $\sigma_0$ act in spin space. \new{The hopping functions, up to next-nearest neighbors and in the periodic gauge, are} \cite{QPI}
\begin{align}
\varepsilon_{\mathrm{U}}(\mathbf{k})
&=
\mu_{\mathrm{U}}
-2t_{\mathrm{U}}\cos(ak_x)
-2t_{\mathrm{ch,U}}\cos(bk_y),
\\[4pt]\nonumber
f_{\mathrm{U}}(\mathbf{k})
&=
-\Delta_{\mathrm{U}}
-2t'_{\mathrm{U}}\cos(ak_x)
-2t'_{\mathrm{ch,U}}\cos(bk_y)
\nonumber\\
&\quad
-4t_{z,\mathrm{U}}
e^{-ick_z/2}
\cos\left(\frac{ak_x}{2}\right)
\cos\left(\frac{bk_y}{2}\right),
\\[4pt]
\varepsilon_{\mathrm{Te}}(\mathbf{k})
&=
\mu_{\mathrm{Te}}
-2t_{\mathrm{ch,Te}}\cos(ak_x),
\\[4pt]
f_{\mathrm{Te}}(\mathbf{k})
&=
-\Delta_{\mathrm{Te}}
-t_{\text{Te}}e^{-ibk_y}
\nonumber\\
&\quad
-2t_{z,\mathrm{Te}}
\cos\left(\frac{ck_z}{2}\right)
\cos\left(\frac{ak_x}{2}\right)
\cos\left(\frac{bk_y}{2}\right).
\end{align}
The lattice constants are $a\simeq0.41$~nm, $b\simeq0.61$~nm, and $c\simeq1.39$~nm. Notice that the half-harmonics in the model are due to the body-centered nature of the system, so the primitive lattice translations are $(\pm a/2, \pm b/2, \pm c/2)$, and the period of the Bloch wave-functions along each axis is $4\pi/a$, $4\pi/b$ and $4\pi/c$. \new{Here $\mu_\alpha$ shifts each band relative to the Fermi energy, and $\Delta_\alpha$ is the intra-cell hopping between the two sublattices. The hopping $t_\alpha$ runs along the chains ($x$ for U, $y$ for Te), between equal sublattices for U and between different sublattices for Te; $t_{\text{ch},\alpha}$ couples neighboring chains, and $t_{z,\alpha}$ couples the layers along $z$. In the U sector, $t'_{\mathrm{U}}$ and $t'_{\text{ch},\mathrm{U}}$ connect the two U sublattices, along and between the chains.}

\new{The off-diagonal term $\mathcal{H}_{\delta}$ in Eq.~\eqref{NormalState} hybridizes the two sectors. As noted in Ref.~\cite{NodalSCDanish}, the constant hybridization compatible with the $D_{2h}$ point group is}
\begin{align}
    \mathcal{H}_{\delta} &= \delta \begin{pmatrix}
    1 & 1 \\
    1 & 1
    \end{pmatrix},
\end{align}
\new{with strength $\delta$; unlike $\delta\rho_0$, it preserves all $D_{2h}$ operations. We use the tight-binding parameters of Refs.~\cite{QPI,wang2025odd}, adapted from DFT~\cite{theuss2024single} to fit the measured areas of the Fermi sheets, with this hybridization (Table~\ref{table:TBParams}).}


\new{In the superconducting state, we use the Nambu spinor} $\Psi_\mathbf{k} =(\psi_{\mathbf{k}}\,\,\,\psi^\dagger_{-\mathbf{k}})^T $.
\new{The Bogoliubov--de Gennes (BdG) Hamiltonian is}
\begin{align}
    H_{\text{BdG}} = \frac{1}{2} \sum_{\mathbf{k}} \Psi^{\dagger}_{\mathbf{k}} \mathcal{H}_{\text{BdG}}(\mathbf{k}) \Psi_{\mathbf{k}}, 
\end{align}
\new{where we dropped a constant, and}
\begin{align}\label{FullModel}
    \mathcal{H}_{\text{BdG}}(\mathbf{k}) = \begin{pmatrix} 
    \mathcal{H}_{0}(\mathbf{k})  & \widehat{\Delta}(\mathbf{k}) \\ 
    \widehat{\Delta}^\dagger(\mathbf{k}) & -\mathcal{H}_{0}^T(-\mathbf{k}) 
    \end{pmatrix}.
\end{align}
\new{The $8\times8$ pairing matrix $\widehat{\Delta}(\mathbf{k})$ describes spin-triplet pairing between sublattices, U$_1$--U$_2$ and Te$_1$--Te$_2$:}
\begin{align}\nonumber
\frac{\widehat{\Delta}(\mathbf{k})}{\Delta_0} =& \bigl(P_{\mathrm{U}} + r_{\mathrm{Te}}\,P_{\mathrm{Te}}\bigr)\otimes\rho_x\otimes\bigl[\mathbf{d}(\mathbf{k})\cdot\boldsymbol{\sigma}\bigr] i\sigma_y\\\label{pairingFunc}
&+ e_{\mathrm{U}}\,P_{\mathrm{U}}\otimes\rho_y\otimes\sigma_\beta\, i\sigma_y ,
\end{align}
where $\Delta_0$ is the pairing strength, $\mathbf{d}(\mathbf{k})$ the momentum dependent {spin-triplet gap function} [$\mathbf{d}(\mathbf{k})
=
-\mathbf{d}(-\mathbf{k})$], \new{$r_{\mathrm{Te}}$ is the relative weight of Te pairing, and $P_\mathrm{U}$ and $P_{\mathrm{Te}}$ project onto the U and Te sectors. The last term is a U intra-dimer pairing, triplet in spin and singlet in sublattice~\cite{PhysRevB.107.144517}, with relative strength $e_\mathrm{U}$; $\beta = x,y,z$ for $B_{2u}$, $B_{3u}$ and $A_u$, respectively, and the term is absent for $B_{1u}$. Table~\ref{TableHarmonics} lists the lowest-order lattice harmonics allowed for $\mathbf{d}(\mathbf{k})$ in each irreducible representation (irrep).}

\new{{ The $A_u$ gap  has no symmetry-imposed nodes, whereas the $B_{1u}$, $B_{2u}$ and $B_{3u}$ gaps vanish by symmetry on lines  along $k_z$, $k_y$ and $k_x$, respectively. Whether these lines intersect the Fermi surface depends on the normal-state electronic structure. For the Fermi surface considered here, both $A_u$ and
$B_{1u}$ are compatible with a fully gapped spectrum,  since the symmetry-imposed zeros of the $B_{1u}$ gap along $k_z$ do not intersect the open Fermi sheets. In contrast, $B_{2u}$ and $B_{3u}$ exhibit
symmetry-imposed point nodes.  Additional accidental nodes may nevertheless occur for any of these pairing states, depending on the
momentum and orbital dependence of the pairing matrix ~\cite{NodalSCDanish}, and this is the case for the gap functions used below (Sec.~\ref{Results}). UTe$_2$ has been reported to be a nodal superconductor~\cite{wang2025odd,hayes2025nodal}, but recent thermal-conductivity data point instead to pseudo-nodes, with a small but finite gap~\cite{hosoi2026pseudo}. We therefore study all four pairing states.} }

\begin{table*}[t]
\caption{\label{tab:table3}Symmetry-allowed lattice harmonics for the components of
the intersublattice vector $\mathbf d^{\Gamma}(\mathbf k)$. {For brevity,} we are using the notation $s_{x},s_{y},s_{z}$ for $\sin(ak_x),\sin(bk_y),\sin(ck_z)$, {and} $c_{x},c_{y},c_{z}$ for $\cos(ak_x),\cos(bk_y),\cos(ck_z)$, respectively, while $\Delta_{\gamma,i}^{\Gamma}$ are dimensionless constants.}
\begin{ruledtabular}
\begin{tabular}{ccccc}
 &$\Gamma=A_u$&$\Gamma=B_{1u}$&$\Gamma=B_{2u}$
&$\Gamma=B_{3u}$\\ \hline 
 $d_x^\Gamma$   &   $\Delta_{x,0}^{\Gamma}s_x
+\Delta_{x,1}^{\Gamma}s_{x/2}c_{y/2}c_{z/2}
$&
$\Delta_{x,0}^{\Gamma}s_y
+\Delta_{x,1}^{\Gamma}c_{x/2}s_{y/2}c_{z/2}
$
&
$\Delta_{x,0}^{\Gamma}s_z
+\Delta_{x,1}^{\Gamma}c_{x/2}c_{y/2}s_{z/2}
$
&
$\Delta_{x,0}^{\Gamma}s_x s_y s_z
+\Delta_{x,1}^{\Gamma}s_{x/2}s_{y/2}s_{z/2}
$ \\
 $d_y^\Gamma$&$\Delta_{y,0}^{\Gamma}s_y
+\Delta_{y,1}^{\Gamma}c_{x/2}s_{y/2}c_{z/2}
$
&
$\Delta_{y,0}^{\Gamma}s_x
+\Delta_{y,1}^{\Gamma}s_{x/2}c_{y/2}c_{z/2}
$
&
$\Delta_{y,0}^{\Gamma}s_xs_ys_z
+\Delta_{y,1}^{\Gamma}s_{x/2}s_{y/2}s_{z/2}
$
&
$\Delta_{y,0}^{\Gamma}s_z
+\Delta_{y,1}^{\Gamma}c_{x/2}c_{y/2}s_{z/2}
$\\
 
 $d_z^\Gamma$&$\Delta_{z,0}^{\Gamma}s_z
+\Delta_{z,1}^{\Gamma}c_{x/2}c_{y/2}s_{z/2}
$
&
$\Delta_{z,0}^{\Gamma}s_xs_ys_z
+\Delta_{z,1}^{\Gamma}s_{x/2}s_{y/2}s_{z/2}
$
&
$\Delta_{z,0}^{\Gamma}s_x
+\Delta_{z,1}^{\Gamma}s_{x/2}c_{y/2}c_{z/2}
$
&
$\Delta_{z,0}^{\Gamma}s_y
+\Delta_{z,1}^{\Gamma}c_{x/2}s_{y/2}c_{z/2}
$\\
\end{tabular}
\end{ruledtabular}
\label{TableHarmonics}
\end{table*}

\section{Topological Invariants}
\label{sec:TopologicalInvariants}

\new{Odd-parity superconductors host protected zero-energy surface modes when a bulk topological invariant is nonzero. For a fully gapped, time-reversal-symmetric odd-parity superconductor, the parity of the strong invariant $w_{3D}\in\mathbb{Z}$ is fixed by the normal state: it is odd if and only if the Fermi surfaces enclose an odd number of time-reversal-invariant momenta (TRIM)~\cite{PhysRevLett.105.097001,PhysRevB.81.220504}. Our Fermi sheets are cylinders open along $k_z$, so each enclosed $k_z$ line contains two TRIM. Consequently, whenever the superconducting spectrum is fully gapped, the three-dimensional winding number $w_{\rm 3D}$ must be even in the weak-pairing limit. { In the presence of bulk nodes, which all four states have for the gap functions of Sec.~\ref{Results}, this invariant is ill-defined, although lower-dimensional topological
invariants can still be defined on gapped lines and planes of the Brillouin zone.}}

\new{The surface spectral functions nevertheless show well-defined zero-energy surface states (Sec.~\ref{Results}), and scattering between them may contribute to the quasiparticle-interference patterns seen below $T_c$~\cite{wang2025odd,aishwarya2026visualizing}. Such states can be protected by invariants defined in gapped planes or lines of the Brillouin zone, which combine additional symmetries, crystalline or spin-rotation, with time reversal and particle--hole symmetry~\cite{PhysRevB.90.165114,PhysRevLett.111.087002,PhysRevB.78.195125}. These invariants fall into three classes: Chern numbers, symmetry-assisted winding numbers on lines, and $\mathbb{Z}_2$ indices on the lines normal to the surface.}

\subsection{Chern numbers}\label{sec:Chern}

\new{A Chern number can be defined in any plane $P$ of the Brillouin zone in which the BdG spectrum is gapped. Let us consider a normal-state symmetry $g$ with representation $R(g)$,} $R(g) \mathcal{H}_{0}(\mathbf{k}) R^{-1}(g) = \mathcal{H}_{0}(g\mathbf{k})$. If the gap function $\widehat{\Delta}(\mathbf{k})$ does not break this symmetry, it transforms as $R(g) \widehat{\Delta}(\mathbf{k}) R^{T}(g) = \chi(g) \widehat{\Delta}(g\mathbf{k})$. Then, $\widetilde{R}(g) \mathcal{H}_{\text{BdG}}(\mathbf{k}) \widetilde{R}^{-1}(g) = \mathcal{H}_{\text{BdG}}(g\mathbf{k})$, where
\begin{align}
    \widetilde{R}(g) = 
        \begin{pmatrix}
            R(g) & 0\\
            0 & [\chi(g)R(g)]^*
        \end{pmatrix},
\end{align}
\new{and $\chi(g)=+1$ ($-1$) for a gap even (odd) under $g$.}

\new{In planes where $g\mathbf{k}=\mathbf{k}+\mathbf{G}$, with $\mathbf{G}$ a reciprocal lattice vector, $\mathcal{H}_{\text{BdG}}(\mathbf{k})$ commutes with $\widetilde{R}(g)$ and splits into blocks,}
\begin{align}
    u(g)\mathcal{H}_{\text{BdG}}(\mathbf{k})u(g)^\dagger =\text{diag} \left(
    \mathcal{H}^{\lambda_1}_{\text{BdG}}(\mathbf{k}) ,\mathcal{H}^{\lambda_2}_{\text{BdG}}(\mathbf{k}), \cdots \right),
\end{align}
\new{where $u(g)$ diagonalizes $\widetilde{R}(g)$ and $\lambda_i$ are its eigenvalues. The Berry curvature of the $n$-th occupied band of block $\lambda_i$, with Bloch states $\ket{u_{n,\mathbf{k}}^{(\lambda_i)}}$, is} 
\begin{align}\label{BerryCon}
\Omega_{n,\beta\gamma}^{(\lambda_i)}(\mathbf{k})
&=
i\left[
\left\langle
\partial_{k_\beta}u_{n,\mathbf{k}}^{(\lambda_i)}
\middle|
\partial_{k_\gamma}u_{n,\mathbf{k}}^{(\lambda_i)}
\right\rangle
-
\left\langle
\partial_{k_\gamma}u_{n,\mathbf{k}}^{(\lambda_i)}
\middle|
\partial_{k_\beta}u_{n,\mathbf{k}}^{(\lambda_i)}
\right\rangle
\right],
\end{align}
\new{and the Chern number of block $\lambda_i$ is the flux of this curvature through $P$,}
\begin{align}
C_{g}^{(\lambda_i)}
&=
\frac{1}{2\pi}
\sum_{n\in\text{occupied}}
\int_{P}
dk_\beta\,dk_\gamma\,
\Omega_{n,\beta\gamma}^{(\lambda_i)}(\mathbf{k}).
\end{align}

\new{Time-reversal symmetry makes the total Chern number vanish, but, as in the quantum spin Hall effect~\cite{PhysRevLett.95.226801,PhysRevLett.96.106802,konig2007quantum}, the blocks can carry opposite nonzero Chern numbers. We therefore use the sector-resolved Chern number}
\begin{align}\label{ChernNumber}
    C_{g}=\frac{C_{g}^{(\lambda_1)}-C_{g}^{(\lambda_2)}}{2}.
\end{align}
\new{It vanishes identically when $\chi(g)=+1$, so only gaps odd under $g$ need to be considered. We compute it with the Fukui--Hatsugai--Suzuki method~\cite{fukui2005chern} on $120\times120$ plaquettes. For the planes on the $(011)$ surface, which passes close to bulk nodes, we refine each plaquette until the flux is $\lesssim 1$ rad.}

\new{For a mirror $g=M_\alpha$, $\alpha=x,y,z$, the planes are $k_\alpha=0$, and Eq.~\eqref{ChernNumber} gives the mirror Chern number $C_{M_\alpha}$~\cite{PhysRevB.78.045426,PhysRevLett.111.056403}; Table~\ref{TableIrreps} shows which irreps allow it. A nonzero $C_{M_\alpha}$ gives $\abs{C_{M_\alpha}}$ helical surface modes with a Dirac dispersion, which cross zero energy at points of the surfaces that preserve $M_\alpha$.}

\new{Without spin-orbit coupling, the normal state is invariant under all spin rotations, but the pairing is not. The $\pi$ spin rotation about the axis $\alpha=x,y,z$,}
\begin{align}\label{Eq::spinSymm}
    \Sigma_\alpha = \rho_0 \otimes \mathds{1}_2 \otimes i\sigma_\alpha,
\end{align}
\new{transforms the pairing as $\Sigma_\alpha \widehat{\Delta}(\mathbf{k}) \Sigma_\alpha^T = -\widehat{\Delta}(\mathbf{k})+2d_\alpha(\mathbf{k}) \sigma_\alpha i \sigma_y$, so it is a symmetry of the superconductor when $d_\alpha=0$, with $\chi(\Sigma_\alpha)=-1$ \cite{7rqg-nydn}. Eq.~\eqref{ChernNumber} then defines the spin Chern number $C_{S_\alpha}$. Since $\Sigma_\alpha$ does not act on momentum, $C_{S_\alpha}$ is defined on \textit{any} gapped plane, not only on mirror planes, and is a function $C_{S_\alpha}(k_\perp)$ of the momentum normal to the plane. It can change only where the bulk gap closes: between two such nodes, a nonzero $C_{S_\alpha}(k_\perp)$ gives surface arcs that connect the projected nodes, on every surface that preserves $k_\perp$. The symmetry $\Sigma_\alpha$ is, however, accidental: spin-orbit coupling and a nonzero $d_\alpha$ break it. As we show in Sec.~\ref{Results}, the states it protects can nevertheless stay close to zero energy when the breaking is weak. They then lie close to a topological phase, and we call them quasi-topological.}

\subsection{One-dimensional windings}

\new{By construction, the BdG Hamiltonian has the particle--hole symmetry $\mathcal{C} \mathcal{H}_{\text{BdG}}(\mathbf{k}) \mathcal{C}^{-1} = -\mathcal{H}_{\text{BdG}}(-\mathbf{k})$, with $\mathcal{C}= \tau_x \otimes \mathds{1}_{N/2} K$, where $\tau_x$ acts in particle--hole space, $N$ is the size of the BdG basis, and $K$ is complex conjugation. The single-component states considered here also preserve time reversal,} $\Theta\mathcal{H}_{\text{BdG}}(\mathbf{k})\Theta^{-1}
=
\mathcal{H}_{\text{BdG}}(-\mathbf{k})$, where the antiunitary time-reversal operator is $\Theta
= \text{diag} \left(
U_T , U_T^*\right)K$ with $
U_T=\mathds{1}_{N/4}\otimes i\sigma_y
$\new{, and $\Theta^2=-1$. Their product gives the chiral operator $\Gamma=i\Theta \mathcal{C}$. A crystalline symmetry $g$ fixes one momentum (mirror planes) or two (rotation axes), and on these subspaces we distinguish $\chi(g)=-1$ from $\chi(g)=+1$.}

\new{The case $\chi(g)=-1$ gives the Chern numbers above. For $\chi(g)=+1$, the symmetry-assisted chiral operator $\Gamma(g)=e^{i\phi_g} \widetilde{R}(g) \Gamma$, with $\phi_g$ chosen so that $\Gamma(g)^2=1$, anticommutes with the BdG Hamiltonian on the invariant subspace, $\{ \Gamma(g), \mathcal{H}_{\text{BdG}}(\mathbf{k}) \}=0$ for $\mathbf{k}=g\mathbf{k} + \mathbf{G}$. In the eigenbasis of $\Gamma(g)$, the Hamiltonian is then block off-diagonal,}
\begin{align}
    v(g)\mathcal{H}_{\text{BdG}}(\mathbf{k})v(g)^\dagger =\begin{pmatrix}
    0 & q_g(\mathbf{k})  \\
    q_g(\mathbf{k}) ^\dagger & 0
\end{pmatrix},
\end{align}
\new{with $v(g)\Gamma(g) v(g)^\dagger = \text{diag}(\mathds{1}_{N/2} , - \mathds{1}_{N/2})$. The winding number of $q_g$ along a line is a topological invariant: when it is nonzero, zero-energy modes appear on the surface perpendicular to that line, provided the surface preserves $g$.}

\new{A mirror $M_\alpha$ fixes $k_\alpha=0$; with $\alpha,\beta,\gamma$ all different, the mirror-assisted winding along $k_\gamma$ at fixed $k_\beta$ is}
\begin{align}\label{MirrorWinding}
    w_{M_\alpha}(k_\beta) = \frac{1}{2\pi} \oint \text{Im} \left[ {\partial_{k_\gamma}} \ln \left(\det\left[ q_{M_\alpha}(k_\beta,k_\gamma) \right] \right) \right] d k_\gamma.
\end{align}
\new{It is defined when the gap stays open along the integration line, and keeps its value as $k_\beta$ varies until the gap closes. A nonzero $w_{M_\alpha}(k_\beta)$ therefore gives zero-energy flat bands on the surface perpendicular to $k_\gamma$, which preserves $M_\alpha$; gap closings cut these flat bands into sections. For instance, a nonzero $w_{M_x}(k_y)$, integrated along $k_z$, gives flat bands on the $(001)$ surface. The same winding can be computed on lower-symmetry surfaces that preserve the mirror, such as $(011)$, $(101)$ and $(110)$.}

\new{A rotation $C_\alpha$ fixes two momenta, $k^*_\beta$ and $k^*_\gamma$, and the rotation-assisted winding gives one number for each rotation-invariant line,}
\begin{align}
w_{C_\alpha}(k^*_\beta, k^*_\gamma) = \frac{1}{2\pi} \oint \text{Im} \left[ {\partial_{k_\alpha}} \ln \left(\det\left[ q_{C_\alpha}(k_\alpha,k^*_\beta, k^*_\gamma) \right] \right) \right] d k_\alpha.
\end{align}
\new{A nonzero $w_{C_\alpha}$ gives point-like zero-energy modes on the surface perpendicular to the rotation axis.} 

\subsection{$\mathbb{Z}_2$ indices}

\new{For a surface with shortest normal reciprocal lattice vector $\mathbf{G}_\perp$, consider the closed normal line}
\begin{equation}
\mathbf{k}(t)=\mathbf{k}_\parallel+t \mathbf{G}_\perp,\qquad t\in[0,1],
\end{equation}
\new{at fixed surface momentum $\mathbf{k}_\parallel$. Each such line is a 1D superconductor, and a nonzero $\mathbb{Z}_2$ index on it implies zero-energy end modes at $\mathbf{k}_\parallel$ on the surface.}

\new{The eight bulk TRIM, $\Gamma(n_1,n_2,n_3)= (n_1 \mathbf{b}_1 + n_2 \mathbf{b}_2 + n_3 \mathbf{b}_3)/2$ with $n_i=0,1$ and $\mathbf{b}_i$ the reciprocal lattice vectors, project pairwise onto the four TRIM of the surface, and each pair $(\mathbf{K}_i,\mathbf{K}'_i)$, $i=1,\dots,4$, is connected by a normal line. On these lines the BdG Hamiltonian keeps time-reversal and particle-hole symmetry, so it belongs to class DIII in one dimension, with a $\mathbb{Z}_2$ index $\nu_i$ given by}~\cite{PhysRevLett.105.097001,PhysRevB.81.220504,PhysRevB.81.134508}
\begin{align}\label{WeakZ2}
    \nu_i=N_{occ}(\mathbf{K}_i) + N_{occ}(\mathbf{K}'_i) \quad\text{  mod 2},
\end{align}
\new{where $N_{occ}(\mathbf{K}_i)$ is the number of occupied Kramers-degenerate normal-state bands at $\mathbf{K}_i$. Thus $\nu_i=1$ if and only if the line from $\mathbf{K}_i$ to $\mathbf{K}'_i$ crosses the Fermi surface an odd number of times. Each surface has four such indices,}
\begin{align}
    \nu=\{\nu_1 , \nu_2, \nu_3, \nu_4  \},
\end{align}
\new{one for each surface TRIM, defined as long as the bulk gap stays open along the corresponding line. A nonzero $\nu_i$ pins a Kramers pair of Majorana zero modes at that surface TRIM. Two properties of these pairs matter for what follows. First, $\nu_i$ is fixed by the normal state alone, so the Majorana pairs appear for all four pairing states and cannot distinguish between them. Second, for our Fermi surface $\nu_i\neq0$ only on the $(011)$ surface, since the normal lines of the $(100)$, $(010)$ and $(001)$ surfaces cross the Fermi sheets an even number of times: Majorana Kramers pairs appear only on the $(011)$ surface.}

\new{Away from the TRIM, time reversal no longer maps the normal line onto itself. When $\Sigma_\alpha$ is a symmetry, however, the operator $\mathcal{C}_{\alpha}=\widetilde{R}(M_\alpha) \mathcal{C}$ acts within each block of $\Sigma_\alpha$ and maps $(k_\alpha,k_\beta,k_\gamma)$ to $(k_\alpha,-k_\beta,-k_\gamma)$. On a surface that preserves $M_\alpha$, it therefore maps onto themselves the normal lines at any $k_\alpha$ with $k_\beta=0$ or at the zone boundary. On these lines, each block is a 1D class D superconductor, with the effective particle--hole symmetry $\mathcal{C}_{\alpha}$, $\mathcal{C}_{\alpha}^2=+1$~\cite{RevModPhys.88.035005}, and has the $\mathbb{Z}_2$ index}
\begin{align}\label{LineInvariant}
\nu_{S_\alpha}(k_\alpha)=\frac{1}{\pi}\oint_0^1 dt\sum_{n\in{\rm occ}}
i\big\langle u^{(\lambda_1)}_{n,\mathbf{k}(t)}\big|\partial_t
u^{(\lambda_1)}_{n,\mathbf{k}(t)}\big\rangle \mod 2,
\end{align}
\new{which $\mathcal{C}_\alpha$ quantizes to $0$ or $1$. At the surface TRIM, $\nu_{S_\alpha}$ reduces to $\nu_i$; away from them, it extends the weak index along the whole line. The end states of these lines are self-conjugate under $\mathcal{C}_\alpha$: they are Majorana modes up to the mirror reflection $M_\alpha$ (Sec.~\ref{sec:STM}).}


\begin{table}[t]
\centering
\caption{\new{Characters $\chi(g)$ of the odd-parity irreps of $D_{2h}$ under the rotations $C_\alpha$ and mirrors $M_\alpha$, and the crystalline invariants that can be nonzero in each case.}}
\label{TableIrreps}
\begin{ruledtabular}
\begin{tabular}{clcccccc}
IR & & $C_x$ & $C_y$ & $C_z$ & $M_x$ & $M_y$ & $M_z$ \\
\hline
\multirow{2}{*}{$A_u$}
& $\chi(g)$ & $+$ & $+$ & $+$ & $-$ & $-$ & $-$ \\
& Invariants & $w_{C_x}$ & $w_{C_y}$ & $w_{C_z}$
& $C_{M_x}$ & $C_{M_y}$ & $C_{M_z}$ \\
\hline
\multirow{2}{*}{$B_{1u}$}
& $\chi(g)$ & $-$ & $-$ & $+$ & $+$ & $+$ & $-$ \\
& Invariants & $0$ & $0$ & $w_{C_z}$
& $w_{M_x}$ & $w_{M_y}$ & $C_{M_z}$ \\
\hline
\multirow{2}{*}{$B_{2u}$}
& $\chi(g)$ & $-$ & $+$ & $-$ & $+$ & $-$ & $+$ \\
& Invariants & $0$ & $w_{C_y}$ & $0$
& $w_{M_x}$ & $C_{M_y}$ & $w_{M_z}$ \\
\hline
\multirow{2}{*}{$B_{3u}$}
& $\chi(g)$ & $+$ & $-$ & $-$ & $-$ & $+$ & $+$ \\
& Invariants & $w_{C_x}$ & $0$ & $0$
& $C_{M_x}$ & $w_{M_y}$ & $w_{M_z}$ \\
\end{tabular}
\end{ruledtabular}
\end{table}

\section{Surface spectral function}\label{sec:SpectralFunction}

\new{To connect the invariants with the surface states, we compute the surface spectral function. The bulk retarded Green's function is}
\begin{align}
    G(\mathbf{k}, E) = \left( (E+i\eta) \mathds{1}_N - \mathcal{H}_{\text{BdG}}(\mathbf{k}) \right)^{-1},
\end{align}
\new{where the broadening $\eta\to0^+$ is set to $\eta=0.3$ meV for numerical convenience. We create the surface by inserting an impurity plane normal to $\hat{\mathbf{r}}_\perp$,}
\begin{align}
    \mathcal{V}(\mathbf{r}) &=
\mathcal{V}\,\delta(r_{\perp}),
\end{align}
where $\mathcal{V} = V_0\,\tau_z\otimes\mathds{1}_{N/2}$\new{, with potential strength $V_0$. For a surface $(hkl)$, with direct and reciprocal lattice vectors $\mathbf{a}_i$ and $\mathbf{b}_i$ ($\mathbf{a}_i\cdot\mathbf{b}_j=2\pi\delta_{ij}$), we split the momentum as} $\mathbf{k}
=
\mathbf{k}_{\parallel}
+\mathbf{k}_{\perp}$,  where $\mathbf{k}_{\parallel}=
k_1\mathbf{e}_1+k_2\mathbf{e}_2$ \new{is conserved in the presence of the plane, and $\mathbf{k}_{\perp}=k_{\perp} \mathbf{e}_{\perp}$. With $\mathbf{G}_{\perp} = h\mathbf{b}_1+k\mathbf{b}_2+l\mathbf{b}_3$ and any vector $\mathbf{q}$ not parallel to $\mathbf{e}_\perp$, the unit vectors are}
\begin{align}
    \mathbf{e}_{\perp} &=
\frac{
\mathbf{G}_{\perp}
}
{
\left| \mathbf{G}_{\perp} \right|
},\\
\mathbf{e}_1
&=
\frac{
\mathbf{q}
-
(\mathbf{q}\cdot\mathbf{e}_{\perp})\mathbf{e}_{\perp}
}{
\left|
\mathbf{q}
-
(\mathbf{q}\cdot\mathbf{e}_{\perp})\mathbf{e}_{\perp}
\right|
},
\\
\mathbf{e}_2
&=
\mathbf{e}_{\perp}\times\mathbf{e}_1.
\end{align}
\new{Fourier transforming along $\mathbf{e}_\perp$ gives the Green's function projected on the planes,}
\begin{align}
G_b(\mathbf{k}_{\parallel},z_{\perp},E)
=
\int_{-\frac{L_{\mathrm{BZ}_{\perp}}}{2}}^{\frac{L_{\mathrm{BZ}_{\perp}}}{2}}
\frac{dk_{\perp}}{L_{\mathrm{BZ}_{\perp}}}\,
e^{ik_{\perp}z_{\perp}}\,
G
\left(
\mathbf{k}_{\parallel}
+
k_{\perp}\mathbf{e}_{\perp},
E
\right),
\end{align}
where $L_{\mathrm{BZ}_{\perp}}
=
\frac{2\pi}{d_{\perp}}
=
\left|\mathbf{G}_{\perp}\right|$ \new{and $d_\perp$ is the distance between consecutive planes. The $T$ matrix of the impurity plane is}
\begin{align}
T(E,\mathbf{k}_{\parallel})
&=
\left[
\mathcal{V}^{-1}
-
G_{\text{b}}(\mathbf{k}_{\parallel},0,E)
\right]^{-1}.
\end{align}
\new{For $\mathcal{V}\to\infty$, the Green's function of the first plane next to the barrier is}
\begin{align}
G_s^{(\sigma)}
(\mathbf{k}_{\parallel},E)
&=
G_b(\mathbf{k}_{\parallel},0,E)-
G_b(\mathbf{k}_{\parallel},\sigma d_{\perp},E)
\nonumber\\
&\quad
\times G_b^{-1}(\mathbf{k}_{\parallel},0,E)
G_b(\mathbf{k}_{\parallel},-\sigma d_{\perp},E),
\end{align}
\new{where $\sigma=\pm1$ selects the side of the plane; the number of neighboring planes needed depends on the range of the hoppings along $\mathbf{e}_\perp$. The surface spectral function is}
\begin{equation}\label{Eq::SurfaceSpectralFunc}
A(\mathbf{k}_{\parallel}, E)
=
-\frac{1}{\pi}
\operatorname{Im}
\operatorname{Tr}_{\text{el}}
\left[
G_s^{(+)}(\mathbf{k}_{\parallel},E)
\right],
\end{equation}
\new{where $\operatorname{Tr}_{\text{el}}$ is the trace over the electron part of Nambu space.}

\section{Results \label{Results}}

\new{We now show the zero-energy surface spectral functions, in the extended zone scheme, together with the invariants that protect the surface states, for the tight-binding parameters of Ref.~\cite{QPI}. Besides the three high-symmetry surfaces, we consider the natural cleavage plane $(011)$, whose surface Brillouin zone is spanned by $k_x$ and $k_P \in [-\pi/d, \pi/d]$, with $d = \sqrt{b^2+c^2}/2$. We take $\Delta_0=0.03$~eV, $r_{\mathrm{Te}}=0.3$ and $e_{\mathrm{U}}=0.5$ in Eq.~\eqref{pairingFunc}, and build $\mathbf{d}(\mathbf{k})$ from the harmonics of Table~\ref{TableHarmonics},}
\begin{align}\label{Eq:Mixing}
h_X(\mathbf{k}) &= (1-\lambda)s_x + \lambda s_{x/2} c_{y/2} c_{z/2},\\
h_Y(\mathbf{k}) &= (1-\lambda)s_y + \lambda s_{y/2}c_{x/2}c_{z/2},\\
h_Z(\mathbf{k}) &= (1-\lambda)s_z + \lambda s_{z/2}c_{x/2}c_{y/2},\\\label{Eq:MixingLast}
h_{XYZ}(\mathbf{k}) &= (1-\lambda)s_x s_y s_z + \lambda s_{x/2}s_{y/2}s_{z/2},
\end{align}
\new{where $\lambda$ mixes the full- and half-angle harmonics; we use $\lambda=40\%$ and $80\%$. For each irrep,}
\begin{align}\label{dvec::Au}
A_u:\quad &\mathbf{d} = \bigl(C_1 h_X,\; C_2 h_Y,\; C_3 h_Z\bigr), && \beta = z,\\\label{dvec::B1u}
B_{1u}:\quad &\mathbf{d} = \bigl(C_2 h_Y,\; C_1 h_X,\; C_{xyz} h_{XYZ}\bigr), && e_{\mathrm{U}} = 0,\\\label{dvec::B2u}
B_{2u}:\quad &\mathbf{d} = \bigl(C_1 h_Z,\; C_{xyz} h_{XYZ},\; C_2 h_X\bigr), && \beta = x,\\\label{dvec::B3u}
B_{3u}:\quad &\mathbf{d} = \bigl(C_{xyz} h_{XYZ},\; C_1 h_Z,\; C_2 h_Y\bigr), && \beta = y,
\end{align}
\new{where $\beta$ is the direction of the U intra-dimer term in Eq.~\eqref{pairingFunc}. We set $C_1=C_2=C_3=1$, and take either $C_{xyz}=0$, which preserves a spin-rotation symmetry, or $C_{xyz}=0.3$, which breaks it. { For these parameters, all four states have accidental bulk nodes at both values of $\lambda$, with point nodes at generic momenta for $A_u$, closed nodal lines elongated along $k_z$ for $B_{1u}$, and point nodes in addition to the symmetry-imposed ones for $B_{2u}$ and $B_{3u}$. These nodes are not required by the crystal symmetry and depend on the detailed structure of the pairing matrix. Nevertheless, the four lines normal to the $(011)$ surface that project onto its surface TRIM remain gapped for all four states and both values of $\lambda$, so the corresponding $\mathbb{Z}_2$ indices are well-defined.}}

\subsection{Irreducible representation $A_u$}

\begin{figure*}[t]
    \centering
    \includegraphics[width=0.9\linewidth]{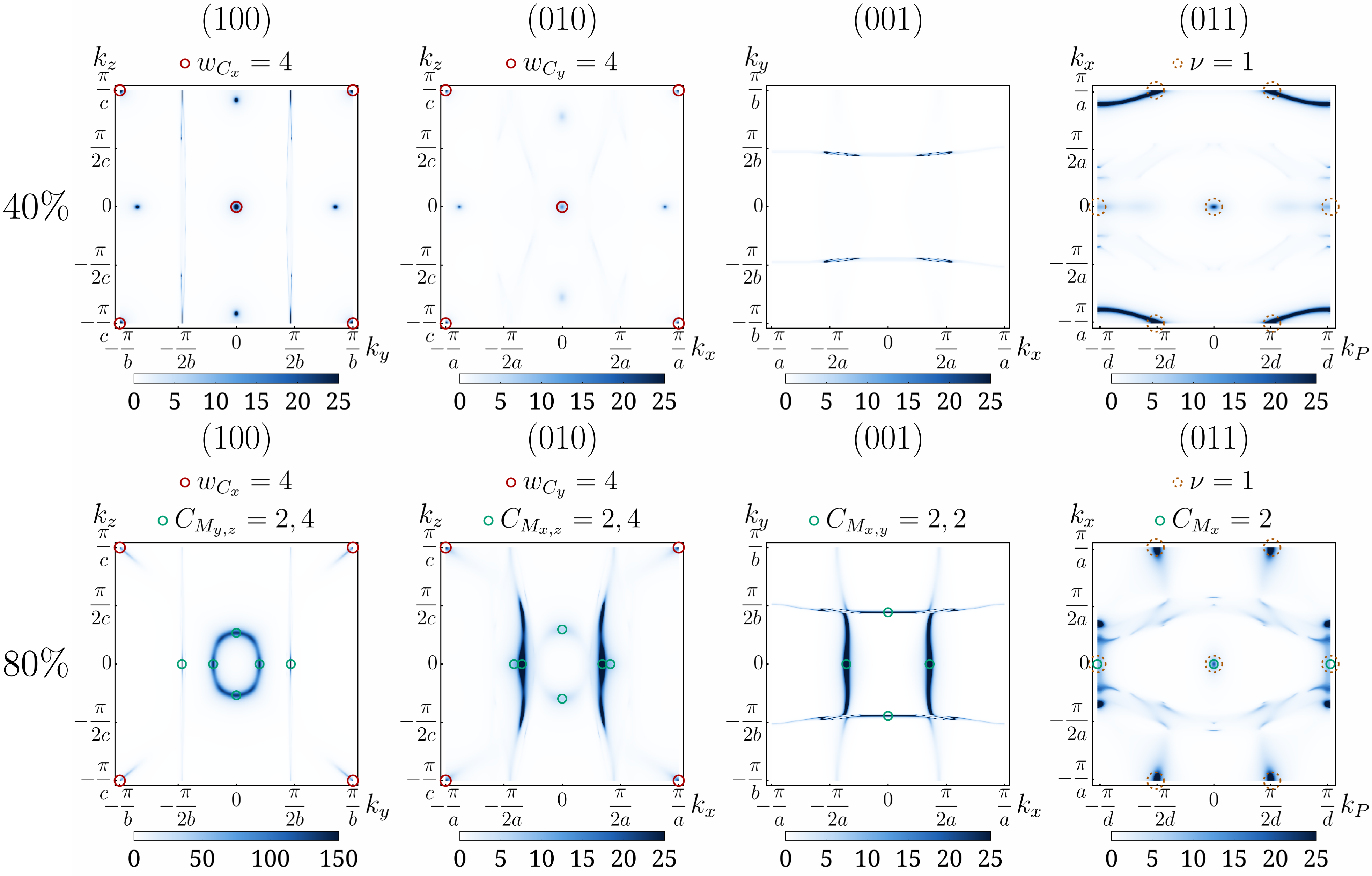}
    \caption{Zero-energy surface spectral function for the $A_u$-pairing state in the corresponding crystal faces, as indicated above each plot. The color bar below each plot indicates the spectral weight at zero energy, $A(\mathbf{k},E=0)$ [Eq. \eqref{Eq::SurfaceSpectralFunc}]. \new{Circles mark the protected states, and their color gives the value of the invariant.} On the left of each row, we {show} the degree of mixing between full and half angles [Eqs. \eqref{Eq:Mixing}-\eqref{Eq:MixingLast}].}
    
    \label{AuPRB}
\end{figure*}
\begin{figure*}[t]
    \centering
    \includegraphics[width=0.9\linewidth]{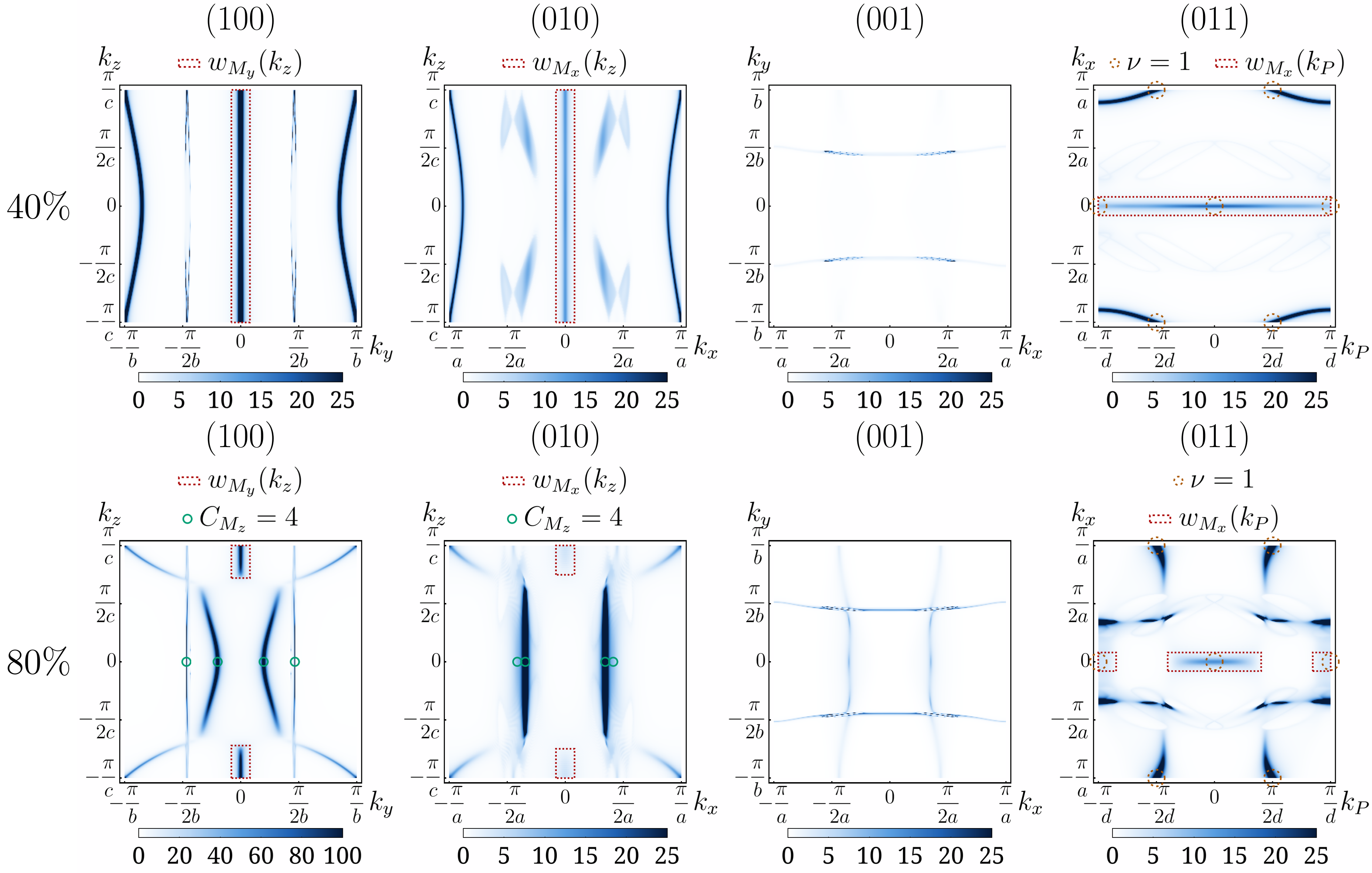}
    \caption{Zero-energy surface spectral function for the $B_{1u}$-pairing state in the corresponding crystal faces, as indicated above each plot. The color bar below each plot indicates the spectral weight at zero energy, $A(\mathbf{k},E=0)$ [Eq. \eqref{Eq::SurfaceSpectralFunc}]. \new{Circles mark the protected states, and their color gives the value of the invariant.} The dotted boxes indicate regions of nonzero invariants. On the left of each row, we indicate the degree of mixing between full and half angles [Eqs. \eqref{Eq:Mixing}-\eqref{Eq:MixingLast}].}
    \label{B1uPRB}
\end{figure*}
 
\new{Figure~\ref{AuPRB} shows the $A_u$ results. On the $(100)$ and $(010)$ surfaces, increasing the mixing from $\lambda=40\%$ to $80\%$ drives a topological transition near the zone center. At $\lambda=40\%$, the zero-energy mode at the zone center is protected by a rotation symmetry, with a nonzero rotation winding. At $\lambda=80\%$, it splits into six modes protected by mirror symmetry, with a nonzero mirror Chern number. In both cases, the states have a Dirac dispersion (Appendix \ref{App:SpectralFunctionCuts}). At the zone corners, the states keep the same protection and invariants at both mixings.}

\new{On the $(001)$ surface, all invariants of Sec.~\ref{sec:TopologicalInvariants} vanish at $\lambda=40\%$, while at $\lambda=80\%$ four states acquire a nonzero mirror Chern number.}

\new{On the $(011)$ surface at $\lambda=40\%$, only the states at the surface TRIM are topological: they carry the weak index, Eq.~\eqref{WeakZ2}, and need no crystalline symmetry. At $\lambda=80\%$, half of these states also acquire a nonzero mirror Chern number, while the weak index is unchanged.}
\subsection{Irreducible representation $B_{1u}$}

\new{Figure~\ref{B1uPRB} shows the $B_{1u}$ results. On the $(100)$ and $(010)$ surfaces at $\lambda=40\%$, mirror-protected flat bands lie on the lines $k_y=0$ and $k_x=0$, respectively, with $w_{M_y}(k_z)=w_{M_x}(k_z)=+4$ over the whole $k_z$ range. At $\lambda=80\%$, the weight leaves the mirror lines near the zone center but stays pinned near the zone boundary, with the same invariant, and the states near the center acquire a mirror Chern number $C_{M_z}=4$. The $(001)$ surface has no nonzero invariant at either mixing. The dispersion of these states is also shown in Appendix \ref{App:SpectralFunctionCuts}.}


\new{On the $(011)$ surface at $\lambda=40\%$, a flat band on the line $k_x=0$ is protected by the mirror winding $w_{M_x}=+2$, and the surface TRIM host the weak-index states, $\nu=1$. At $\lambda=80\%$, the flat band splits near $k_P\approx\pm\pi/(2d)$: it stays pinned near the zone center with the same invariant, while near the zone boundary the winding changes sign, to $w_{M_x}=-2$. The weak index is the same at both mixings.}

\subsection{Irreducible representation $B_{2u}$}
\begin{figure*}[t]
    \centering
    
    \includegraphics[width=0.9\linewidth]{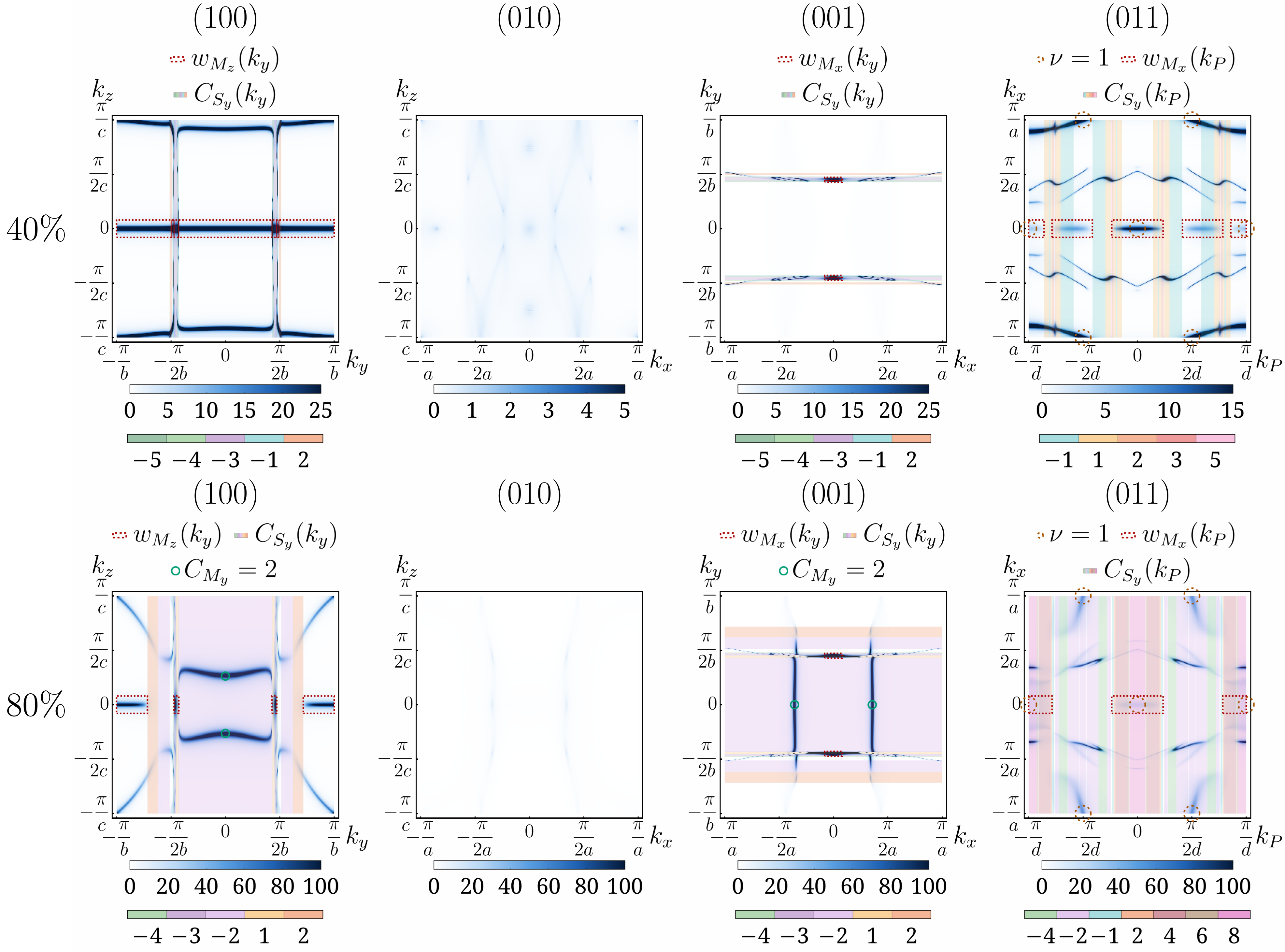}
    \caption{Zero-energy surface spectral function for the $B_{2u}$ pairing state in the corresponding crystal faces, as indicated above each plot. \new{Circles mark the protected states, and their color gives the value of the invariant.} The dotted boxes indicate regions of nonzero invariants. \new{Colored regions are those where $C_{S_y}$ is nonzero; the sectioned color bar below each plot gives its value.} On the left of each row, we indicate the degree of mixing between full and half angles [Eqs. \eqref{Eq:Mixing}-\eqref{Eq:MixingLast}].}
    \label{B2uPRB}
\end{figure*}

\new{Figure~\ref{B2uPRB} shows the $B_{2u}$ results. Since $C_{xyz}=0$ in Eq.~\eqref{dvec::B2u}, the spin rotation $\Sigma_y$ is a symmetry, and the colored regions mark where the spin Chern number $C_{S_y}$ is nonzero.}

\new{On the $(100)$ surface at $\lambda=40\%$, a flat band at $k_z=0$ spans the whole $k_y$ range, protected by $M_z$ with $|w_{M_z}(k_y)|=4$. In the narrow windows $0.43\,\pi/b\lesssim|k_y|\lesssim0.5\,\pi/b$, near $k_y\approx\pm\pi/(2b)$, gap closings raise the winding to $6$ and $8$ before it returns to $4$, and the spin Chern number $C_{S_y}(k_y)$ is nonzero in these windows only. At $\lambda=80\%$, $w_{M_z}(k_y)$ vanishes for $\abs{k_y}\lesssim0.7\,\pi/b$, apart from a very narrow region near $0.5\,\pi/b$, so the central flat band leaves $k_z=0$, and the region with $C_{S_y}\neq0$ grows to cover these states. The flat bands near the zone boundary stay at $k_z=0$, with $|w_{M_z}|=4$. In addition, the plane $k_y=0$ acquires a mirror Chern number $C_{M_y}=2$, which protects the two states that cross zero energy on the line $k_y=0$.}

\new{On the $(010)$ surface, all invariants vanish or are undefined, so its states are not protected. On the $(001)$ surface at $\lambda=40\%$, states protected by $M_x$, with $\abs{w_{M_x}(k_y)}=2$, appear only in the narrow windows $0.43\,\pi/b\lesssim|k_y|\lesssim0.47\,\pi/b$, where the gap closes several times; the spin Chern number $C_{S_y}(k_y)$ is nonzero, and changes several times, in slightly wider windows, up to $\abs{k_y}\approx0.51\,\pi/b$. At $\lambda=80\%$, the region with $C_{S_y}\neq0$ grows considerably, and further states are protected by a mirror Chern number $C_{M_y}=2$.}

\new{On the $(011)$ surface, three invariants are nonzero at both mixings: the weak index, the mirror winding $w_{M_x}(k_P)$ and the spin Chern number $C_{S_y}(k_P)$. The weak index, Eq.~\eqref{WeakZ2}, protects the states at the four surface TRIM. At $\lambda=40\%$, the mirror winding gives five sections of flat bands on the line $k_x=0$, all with $\abs{w_{M_x}(k_P)}=2$, separated by gap closings at $\abs{k_P}\approx0.24$, $0.42$, $0.78$ and $0.86\,\pi/d$. At $\lambda=80\%$, the two intermediate sections are gapped, while those near the zone center and boundary keep $\abs{w_{M_x}}=2$. The spin Chern number changes several times, mostly at the same gap closings: it is nonzero in separate sections at $\lambda=40\%$, and over almost the whole zone at $\lambda=80\%$.}

\begin{figure*}[t]
    \centering
    
    \includegraphics[width=0.9\linewidth]{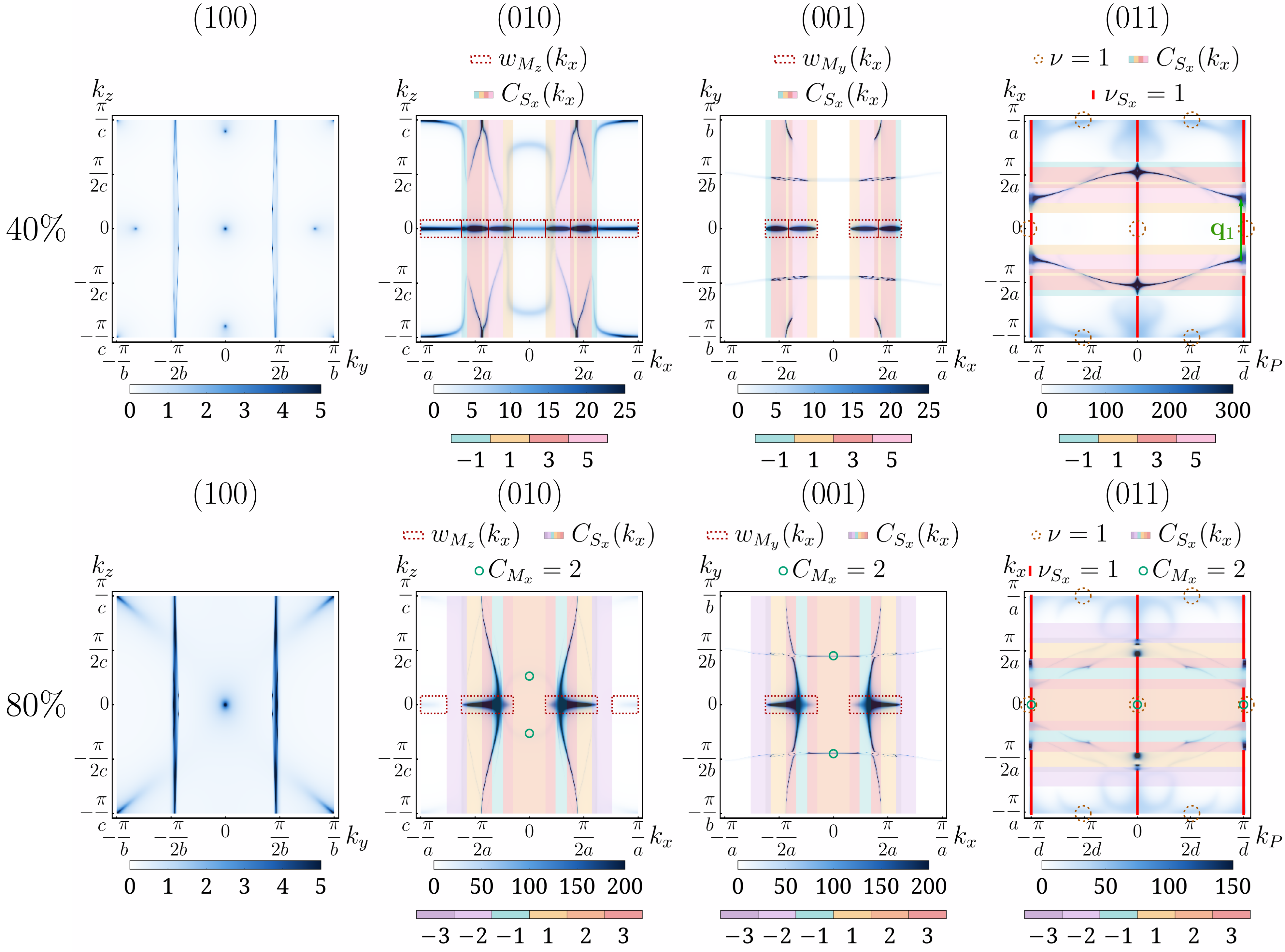}
    \caption{Zero-energy surface spectral function for the $B_{3u}$ pairing state in the corresponding crystal faces, as indicated above each plot. The color bar below each plot indicates the spectral weight at zero energy, $A(\mathbf{k},E=0)$ [Eq. \eqref{Eq::SurfaceSpectralFunc}]. \new{Circles mark the protected states, and their color gives the value of the invariant.} The dotted boxes indicate regions of nonzero invariants. \new{Colored regions are those where $C_{S_x}$ is nonzero; the sectioned color bar below each plot gives its value.} On the left of each row, we indicate the degree of mixing between full and half angles [Eqs. \eqref{Eq:Mixing}-\eqref{Eq:MixingLast}]. { For the $(011)$ surface at $\lambda=40\%$ mixing, we show the scattering wave vector $\mathbf{q}_1$.}}
    \label{B3uPRB}
\end{figure*}

\subsection{Irreducible representation $B_{3u}$}

\new{Figure~\ref{B3uPRB} shows the $B_{3u}$ results. Since $C_{xyz}=0$ in Eq.~\eqref{dvec::B3u}, the $\pi$ spin rotation $\Sigma_x$, Eq.~\eqref{Eq::spinSymm}, is a symmetry, and the spin Chern number $C_{S_x}$ can be nonzero.}

\new{On the $(100)$ surface, all invariants vanish or are undefined, so its states are not protected. On the $(010)$ surface at $\lambda=40\%$, a flat band at $k_z=0$ is protected by $M_z$. Its winding is nonzero for all $k_x$, $\abs{w_{M_z}(k_x)}=4\rightarrow6\rightarrow2\rightarrow4$ from the zone center to the boundary, and gap closings at $\abs{k_x}\approx0.15$, $0.37$ and $0.62\,\pi/a$ cut it into seven sections. The spin Chern number $C_{S_x}(k_x)$ is nonzero for $0.15\,\pi/a\lesssim\abs{k_x}\lesssim0.62\,\pi/a$, with values $1\rightarrow5\rightarrow3\rightarrow1\rightarrow3\rightarrow-1$. At $\lambda=80\%$, three of the sections are gapped; the remaining four stay at $k_z=0$, protected by $M_z$ with $\abs{w_{M_z}}=2$ for $0.15\,\pi/a\lesssim\abs{k_x}\lesssim0.62\,\pi/a$ and $4$ for $\abs{k_x}\gtrsim0.76\,\pi/a$, and the region with $C_{S_x}\neq0$ grows to $\abs{k_x}\lesssim0.76\,\pi/a$. Two further states appear at $k_x=0$, protected by a mirror Chern number $C_{M_x}=2$. Their weight is much smaller than that of the other states, so they are barely visible in Fig.~\ref{B3uPRB}.}

\new{On the $(001)$ surface at $\lambda=40\%$, flat bands at $k_y=0$ are protected by $M_y$, with $\abs{w_{M_y}(k_x)}=2$ for $0.15\,\pi/a\lesssim\abs{k_x}\lesssim0.62\,\pi/a$ and zero otherwise; a gap closing at $\abs{k_x}\approx0.41\,\pi/a$ cuts them into four sections. The spin Chern number $C_{S_x}(k_x)$ is the same as on $(010)$, since both surfaces project the same planes $k_x=\text{const}$. At $\lambda=80\%$, the gap closing at $0.41\,\pi/a$ disappears and the four sections merge into two, still protected by $M_y$ with $\abs{w_{M_y}}=2$, while the region with $C_{S_x}\neq0$ grows. As on $(010)$, two faint states protected by $C_{M_x}=2$ appear at $k_x=0$, near $k_y\approx\pm0.45\,\pi/b$.}

\new{On the $(011)$ surface at $\lambda=40\%$, three invariants are nonzero: the weak index, the spin Chern number $C_{S_x}(k_x)$ and the line index $\nu_{S_x}$, Eq.~\eqref{LineInvariant}. At $\lambda=80\%$, the mirror Chern number $C_{M_x}$ is also nonzero, for the surface TRIM at $k_x=0$. The weak index protects the states at the four surface TRIM at both mixings. The spin Chern number $C_{S_x}(k_x)$ is the same as on $(010)$ and $(001)$, since the planes $k_x=\text{const}$ also project onto lines of the $(011)$ surface: it is nonzero for $0.15\,\pi/a\lesssim\abs{k_x}\lesssim0.62\,\pi/a$ at $\lambda=40\%$, and for $\abs{k_x}\lesssim0.76\,\pi/a$ at $\lambda=80\%$. The line index $\nu_{S_x}$ is nontrivial on the line $k_P=0$ for $\abs{k_x}\lesssim0.43\,\pi/a$ and $\abs{k_x}\gtrsim0.63\,\pi/a$, and on the zone edge $k_P=\pm\pi/d$ for $\abs{k_x}\lesssim0.15\,\pi/a$ and $\abs{k_x}\gtrsim0.44\,\pi/a$, at both mixings; it changes at the same gap closings as $C_{S_x}(k_x)$.} 

\subsection{Relation to STM experiments and the QPI}\label{sec:STM}

\begin{figure}[b]
    \centering
        \includegraphics[width=1\linewidth]{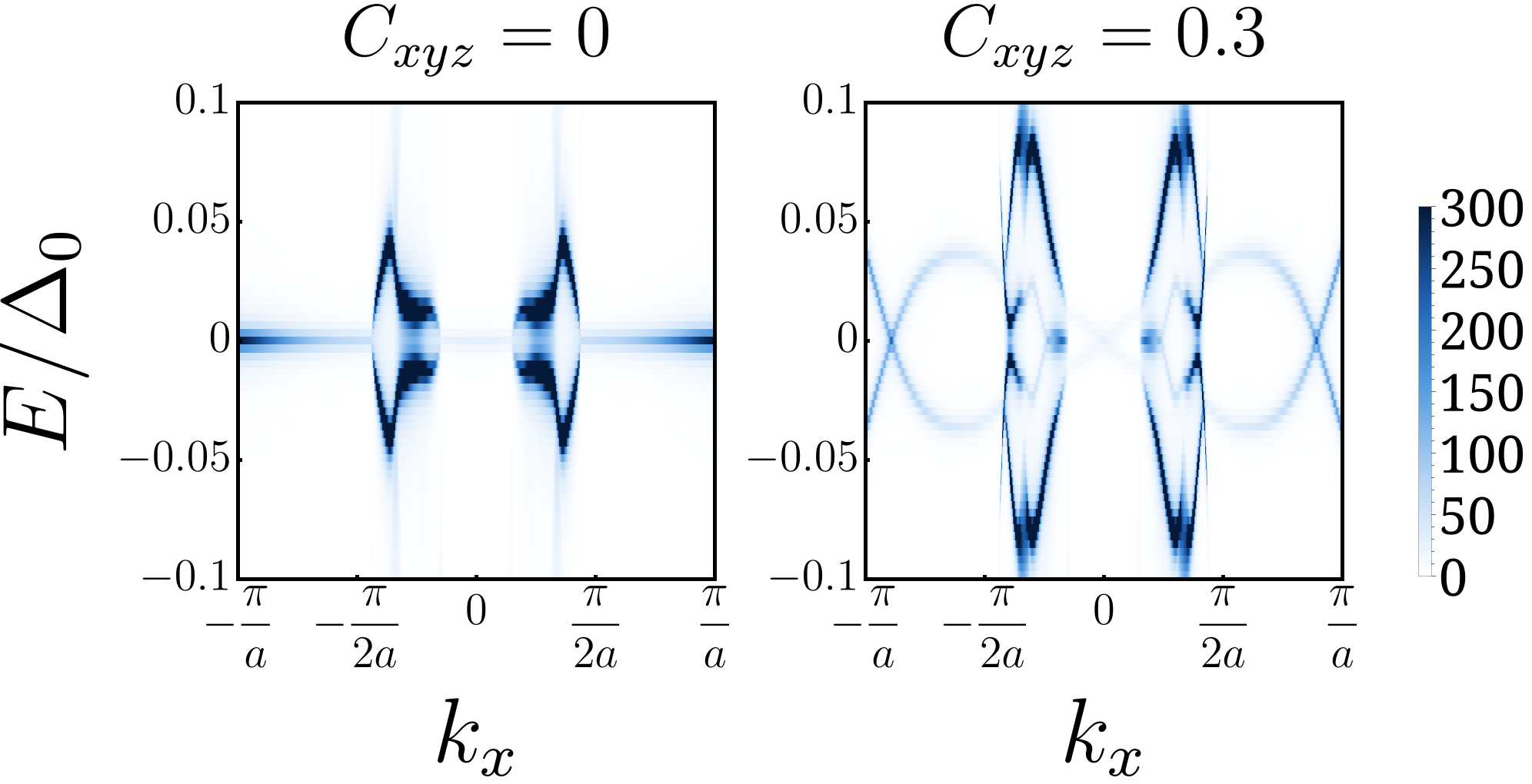}
    \caption{Energy dispersions for the $B_{3u}${-pairing} state, Eq. \eqref{dvec::B3u}, at mixing $\lambda=40\%$ on the $(011)$ surface\new{, along $k_P=\pi/d$,} for $C_{xyz}=0$ and $C_{xyz}=0.3$, as indicated above each plot. \new{A gap opens for $C_{xyz}\neq0$, while the Kramers pair at the surface TRIM $k_x=0$ stays at zero energy.}}
    \label{CutB3uPRBdx0dxnon0}
\end{figure}

\begin{newtext}
Quasiparticle-interference experiments on the cleavage plane, labeled $(0\bar{1}1)$ in Ref.~\cite{wang2025odd} and equivalent by the mirror $M_y$ to our $(011)$ surface, identified six scattering wave vectors $\mathbf{q}_i$, $i=1,\dots,6$. In the basis $\widehat{\mathbf{k}}_x,\widehat{\mathbf{k}}_P$, they read
\end{newtext}
\begin{align}\nonumber
    \mathbf{q}_1 &= \left(0.58\,\frac{\pi}{a},\; 0\right), &
    \mathbf{q}_2 &= \left(0.86\,\frac{\pi}{a},\; \frac{\pi}{d}\right), &\nonumber\\
    \mathbf{q}_3 &= \left(0.58\,\frac{\pi}{a},\; \frac{2\pi}{d}\right), &\mathbf{q}_4 &= \left(0,\; \frac{2\pi}{d}\right), \nonumber\\ 
    \mathbf{q}_5 &= \left(-0.28\,\frac{\pi}{a},\; \frac{\pi}{d}\right), & \mathbf{q}_6 &= \left(1.14\,\frac{\pi}{a},\; 0\right).
\end{align}
\begin{newtext}
The wave vector $\mathbf{q}_1$ appears only in the superconducting state, which led Refs.~\cite{wang2025odd,QPI} to favor $B_{2u}$ and, more strongly, $B_{3u}$ pairing. Among all irreps (Figs.~\ref{AuPRB}, \ref{B1uPRB}, \ref{B2uPRB} and \ref{B3uPRB}), only $B_{3u}$ shows zero-energy states $\mathbf{q}_1$ apart: at $\lambda=40\%$, they lie near $k_P=\pi/d$ and $k_x\approx\pm0.29\,\pi/a$. They are protected by the accidental symmetry $\Sigma_x$, Eq.~\eqref{Eq::spinSymm}, through a nonzero spin Chern number $C_{S_x}(k_x)$. { At $\lambda=80\%$ the spin Chern number at this $k_x$ drops from $\abs{C_{S_x}}=5$ to $1$, and the pair of crossings near $k_P=\pi/d$ is lost. The same surface band stays at $\abs{E}\approx0.04\,\Delta_0$ there, and its zero-energy states move to $\abs{k_x}\approx0.4\,\pi/a$, about $0.8\,\pi/a$ apart.} The states separated by $\mathbf{q}_6$, on the line $k_P=0$, have about the same weight at both mixings and are also protected by $\Sigma_x$.

Symmetry explains why only $B_{3u}$ produces such states. First, only the $B_{3u}$ gap vanishes by symmetry on lines along $k_x$, so only $B_{3u}$ has symmetry imposed nodes that project onto the zone edge of the $(011)$ surface at finite $k_x$, and the states $\mathbf{q}_1$ apart lie between projections of two nodes, at $\abs{k_x}\approx0.15\pi/a$ and $0.44\pi/a$. The symmetry-imposed nodes of $B_{2u}$ lie on lines along $k_y$, which project onto the line $k_x=0$. The symmetry-imposed nodes of the $B_{1u}$ gap along $k_z$ do not intersect the open Fermi sheets, while $A_u$ has no symmetry-imposed nodes. { The accidental nodes found for these two pairing states depend on the detailed form of the gap.} Second, $\mathbf{q}_1$ connects states at $\pm k_x$ on the same line $k_P$, which the surface mirror $M_x$ exchanges. A nonmagnetic impurity conserves the spin component $S_\alpha$ that the pairing conserves when $d_\alpha=0$, and $M_x$ preserves $S_x$ but reverses $S_y$ and $S_z$. Scattering between such mirror partners is therefore allowed for $B_{3u}$, but forbidden for $B_{2u}$ and $B_{1u}$ as long as $C_{xyz}=0$.

The symmetry $\Sigma_x$ is exact only when spin-orbit coupling is neglected and the $\mathbf{d}$ vector has no $x$ component, $C_{xyz}=0$ in Eq.~\eqref{dvec::B3u}. Neither condition is imposed by the crystal: the $B_{3u}$ irrep allows a nonzero $C_{xyz}$, and spin-orbit coupling, which our normal-state model neglects, also breaks $\Sigma_x$. The $\mathbf{q}_1$ states are therefore not topological in the strict sense. Figure~\ref{CutB3uPRBdx0dxnon0} shows the energy dispersion along $k_P=\pi/d$ at $\lambda=40\%$, for $C_{xyz}=0$ (a cut of Fig.~\ref{B3uPRB}) and $C_{xyz}=0.3$. A finite $C_{xyz}$ makes $C_{S_x}$ ill-defined and gaps the states $\mathbf{q}_1$ apart, while the Kramers pair at the surface TRIM $k_x=0$ stays at zero energy.
\end{newtext}

\begin{newtext}
However, this gap is small, about $7$\% of $\Delta_0$ for $C_{xyz}=0.3$, and it stays small as long as the symmetry breaking is weak. The $\mathbf{q}_1$ states therefore lie close to a topological phase, the one realized when $\Sigma_x$ is exact, and keep its zero-energy states almost unchanged. In the sense of Sec.~\ref{sec:Chern}, they are quasi-topological. { Scaled to the measured gap of UTe$_2$, about $0.3$meV \cite{wang2025odd}, such a shift would be of order $20 \mu$eV, below the thermal broadening of present STM spectra, although of the same order as the energy resolution.} In experiment, quasi-topological states would thus be hard to distinguish from protected ones. This argument assumes that spin-orbit coupling also breaks $\Sigma_x$ only weakly for the states near the Fermi level. The same conclusions hold for the states separated by $\mathbf{q}_6$. { A similar gap-opening mechanism associated with the breaking of accidental spin conservation was identified in Ref. \cite{7rqg-nydn} for the \(B_{3u}\) state on the (011) surface. Here, we establish its connection with the spin-resolved topological invariants and identify its consequences for the experimentally observed QPI wave vectors.}

A state being protected or being Majorana are different properties. A zero-energy state is a Majorana mode if the particle-hole operator $\mathcal{C}$ maps it onto itself. Since $\mathcal{C}$ acts in momentum as $\mathbf{k}_\parallel \rightarrow -\mathbf{k}_\parallel$, this is possible only at the surface TRIM, as for the Kramers pairs protected by $\nu_i$. On a line where a surface mirror $M_\alpha$ brings $-\mathbf{k}_\parallel$ back onto $\mathbf{k}_\parallel$, zero-energy states can still be chosen self-conjugate under $\widetilde{R}(M_\alpha)\mathcal{C}$, provided this antiunitary operator squares to $+1$, which is the case when the gap is odd under $M_\alpha$. This is the usual meaning of a Majorana flat band~\cite{PhysRevB.83.224511,PhysRevB.84.060504}. The mirror-protected flat bands of the high-symmetry surfaces are of this type, and so are the $B_{3u}$ states protected by $\nu_{S_x}$ on the lines $k_P=0$ and $k_P=\pi/d$ of the $(011)$ surface, which are end states of the class D lines of Eq.~\eqref{LineInvariant}. For the other cases, the partner of a zero-energy state at $\mathbf{k}_\parallel$ is at $-\mathbf{k}_\parallel$, and the two form one ordinary fermion. This is the case for the flat bands of $B_{1u}$ and $B_{2u}$ on the $(011)$ surface: they run along $k_P$ at $k_x=0$, while the only mirror of this surface, $M_x$, reverses $k_x$. It is also the case for the states $\mathbf{q}_1$ apart. At $\abs{k_x}\approx0.29\,\pi/a$, $\nu_{S_x}$ vanishes on the line $k_P=\pi/d$, so nothing pins these states to that line, and their zero-energy crossings generically form pairs at $k_P=\pm(\pi/d-\delta)$, which $\widetilde{R}(M_x)\mathcal{C}$ exchanges. On the $(011)$ surface, the only strict Majorana modes are thus the Kramers pairs, which are the same for all pairing states, while the $\mathbf{q}_1$ states, which single out $B_{3u}$, are ordinary Bogoliubov quasiparticles. The local density of states measured by STM does not, by itself, distinguish them from Majorana modes.

This picture also has a testable consequence. The spin Chern number $C_{S_x}(k_x)$ is defined on the planes $k_x=\text{const}$, which project onto lines of every surface that preserves $k_x$. Quasi-topological states similar to the $\mathbf{q}_1$ states should therefore also appear on the $(010)$ and $(001)$ surfaces (Fig.~\ref{B3uPRB}), with a scattering wave vector $\mathbf{Q}_1$ analogous to $\mathbf{q}_1$. In our model, however, these states are less sharply localized than on the $(011)$ surface.
\end{newtext}

\section{Conclusion}\label{sec:Conclusion}

\begin{newtext}
We have investigated the nature of the zero-energy surface states of UTe$_2$ by calculating the surface spectral functions for all four odd-parity pairing states, both on the three high-symmetry surfaces and on the natural cleavage plane $(011)$, and identifying the origin of their topological protection, where it exists.

Our analysis reveals three classes of states with different degrees of robustness. The most robust are Kramers pairs of Majorana zero modes, which appear exclusively on the $(011)$ surface, at its time-reversal-invariant momenta. Protected by time-reversal symmetry alone, they are present for all four pairing states and both gap shapes considered in this work. A second class owes its existence to the mirror and rotation symmetries of the crystal and is more sensitive to the detailed structure of the superconducting gap. A third class relies on an additional spin-rotation symmetry that is not required by the crystal symmetry.

Interestingly, it is this last class that appears to be the most relevant to recent experiments. For $B_{3u}$ pairing, favored by quasiparticle interference measurements~\cite{QPI,wang2025odd}, it includes the surface states connected by $\mathbf{q}_1$, the scattering wave vector observed only below $T_c$. Among the four pairing states, only $B_{3u}$ has symmetry-imposed nodes along $k_x$ and allows scattering by a nonmagnetic impurity between the corresponding states at opposite $k_x$. Although a symmetry-allowed component of the order parameter can open a gap in these surface states, the resulting gap is smaller than the energy resolution of current STM experiments when the symmetry breaking is weak. We therefore refer to these states as quasi-topological: they are not strictly protected, but their proximity to a topological phase makes them difficult to distinguish experimentally from genuinely protected states. Our analysis also predicts similar features on the $(010)$ and $(001)$ surfaces.

Topological protection and Majorana character are, however, distinct properties.
Away from the time-reversal-invariant momenta, a zero-energy state can be its own antiparticle only in a generalized sense, as in the case of mirror Majorana modes, for which particle-hole conjugation must be combined with a mirror reflection.
Other topologically protected states, such as the flat bands of $B_{1u}$ and $B_{2u}$ on the $(011)$ surface, are ordinary Bogoliubov quasiparticles, as are the states connected by $\mathbf{q}_1$.
Thus, the only genuine Majorana modes on the cleavage plane are common to all four pairing states, whereas the states that distinguish $B_{3u}$ are neither strictly topological nor Majorana.

Our results highlight a striking contrast: the surface states that are most accessible experimentally are not necessarily those with the strongest topological protection.
In UTe$_2$, the nature of these states depends crucially on the extent to which spin-orbit coupling and the $x$ component of the $\mathbf{d}$ vector break an otherwise protecting symmetry.
\end{newtext}

\section{Acknowledgments}

All calculations were performed on the IPhT Kanta cluster. H.F. acknowledges funding from the Conselho Nacional de Desenvolvimento Cient\'{i}fico e Tecnol\'{o}gico (CNPq) under Grants No. 305575/2025-2, 404274/2023-4, and 407658/2025-4. H.F. also  acknowledges the support of the INCT project Advanced Quantum Materials, involving the Brazilian agencies CNPq (Grant No. 408766/2024-7), FAPESP (Grant No. 2025/27091-3), and CAPES.

\bibliography{UTe2Topo}   
\vfill
\appendix

\section{Spectral function cuts \label{App:SpectralFunctionCuts}}

\begin{figure}[h!]
    \centering
    \includegraphics[width=\linewidth]{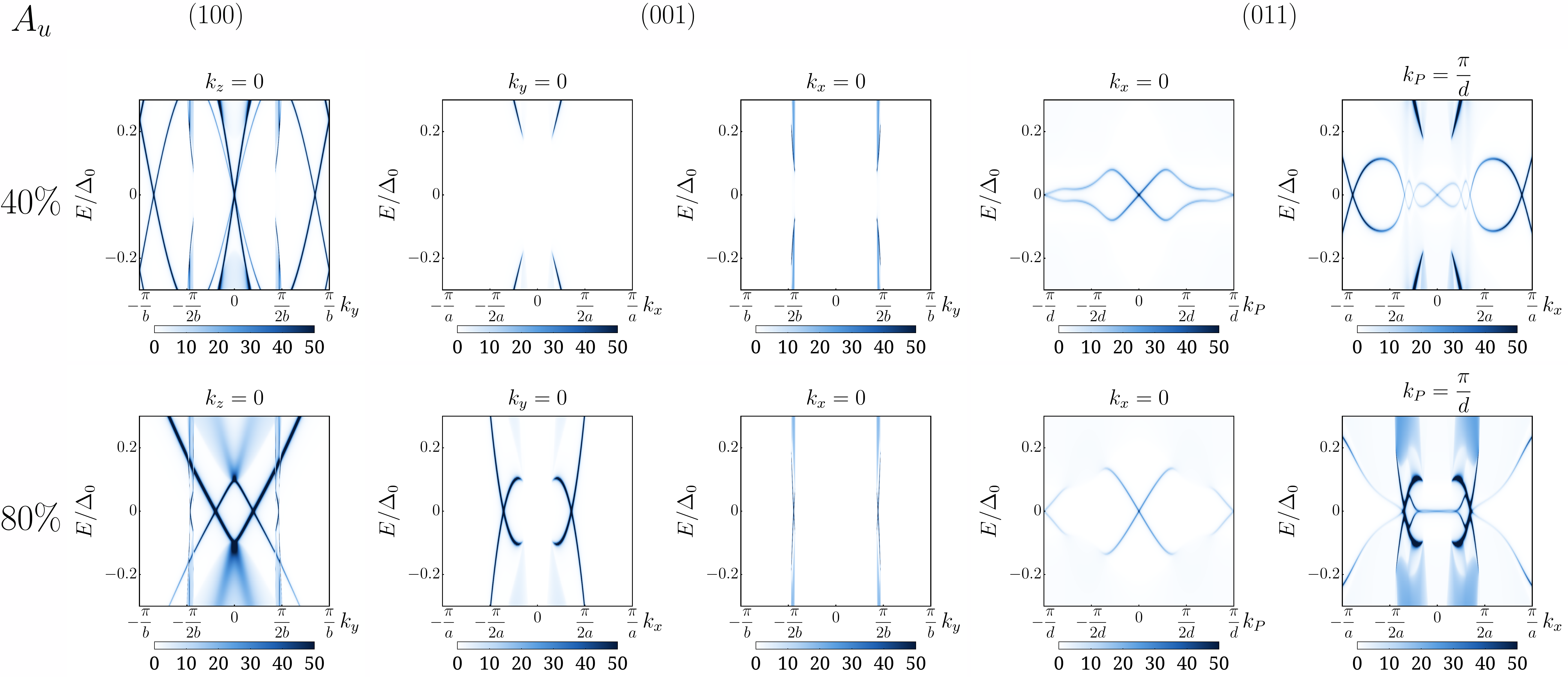}
    \caption{Energy dispersion for line cuts of the surface spectral function for irrep $A_u$, i.e., Fig. \ref{AuPRB} along the $(100)$, $(001)$ and $(011)$ surfaces.}
    \label{fig:AuCuts}
\end{figure}

\begin{figure}[h!]
    \centering
    \includegraphics[width=0.8\linewidth]{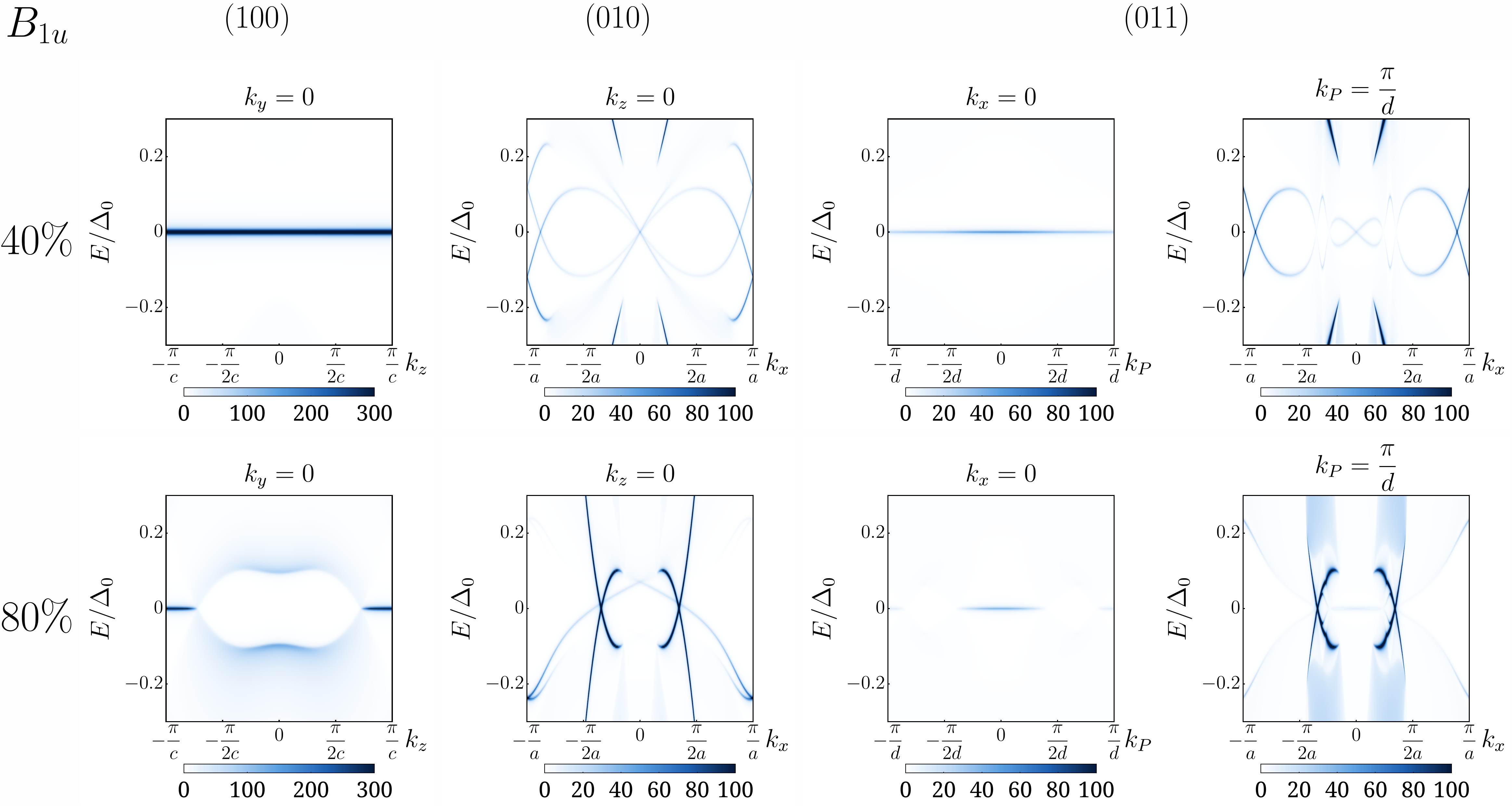}
    \caption{Energy dispersion for line cuts of the surface spectral function for irrep $B_{1u}$, i.e., Fig. \ref{B1uPRB} along the $(100)$, $(010)$ and $(011)$ surfaces.}
    \label{fig:B1uCuts}
\end{figure}

\begin{figure*}
    \centering
    \includegraphics[width=0.75\linewidth]{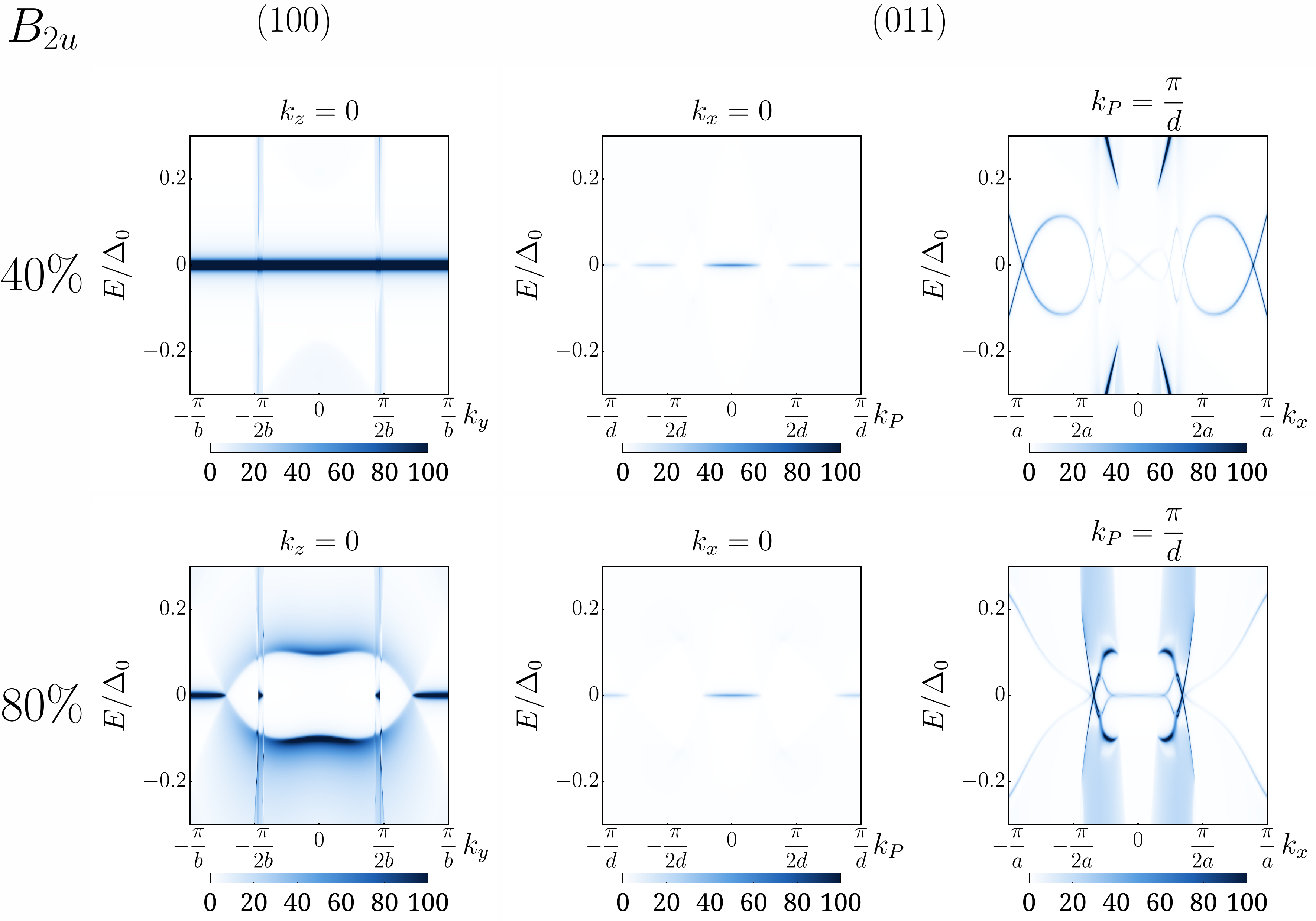}
    \caption{Energy dispersion for line cuts of the surface spectral function for irrep $B_{2u}$, i.e., Fig. \ref{B2uPRB} along the $(100)$  and $(011)$ surfaces.}
    \label{fig:B2uCuts}
\end{figure*}

\begin{figure*}
    \centering
    \includegraphics[width=\linewidth]{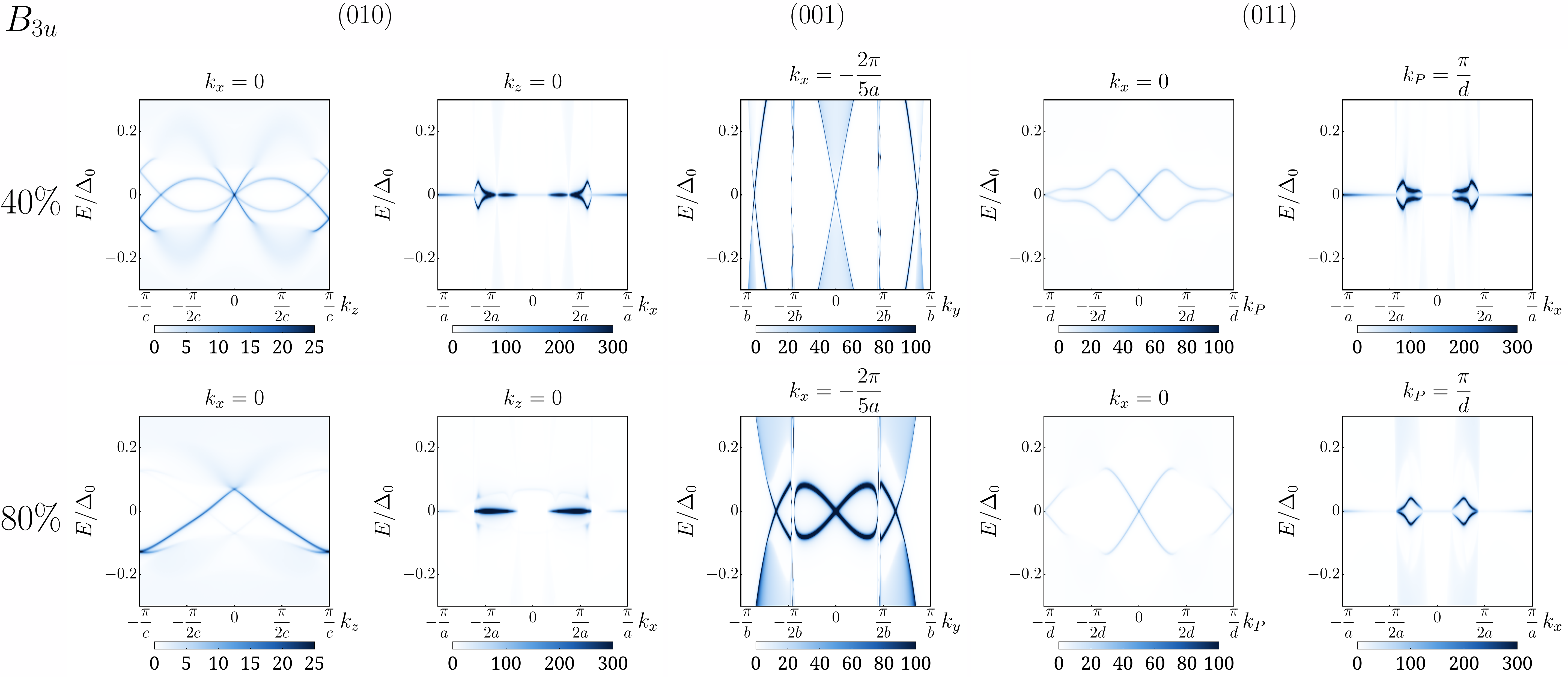}
    \caption{Energy dispersion for line cuts of the surface spectral function for irrep \new{$B_{3u}$}, i.e., Fig. \ref{B3uPRB} along the $(010)$, $(001)$ and $(011)$ surfaces.}
    \label{fig:B3uCuts}
\end{figure*}

In this appendix, we show the energy dispersion of the states considered in Sec. \ref{Results}. For each surface $(hkl)$, we plot the surface spectral function $A(\mathbf{k}_\parallel,E)$ along selected cuts of the two-dimensional surface Brillouin zone, fixing one of the momenta and varying the other (see Figs. \ref{fig:AuCuts}, \ref{fig:B1uCuts}, \ref{fig:B2uCuts} and \ref{fig:B3uCuts}). The fixed momentum is indicated above each panel, and on the left side we indicate the mixing of half and full harmonics, Eqs. \eqref{Eq:Mixing}-\eqref{Eq:MixingLast}, with all parameters kept as in Sec. \ref{Results}.

These cuts allow us to distinguish between linearly dispersing surface states and zero-energy flat bands,  and to follow their evolution as the harmonic content
of the gap is varied from $\lambda=40\%$ to $\lambda=80\%$. In particular, they show the
Dirac dispersion of states associated with nonzero mirror Chern numbers and rotation-assisted winding numbers, some of which carry very little spectral
weight in the zero-energy maps.

The dispersion of the flat bands depends on the direction of the momentum cut. For instance, for $B_{3u}$ pairing on the $(001)$ surface at $\lambda=80\%$ (Fig. \ref{fig:B3uCuts}), the cut along $k_y=0$ reveals
zero-energy flat bands over finite intervals of $k_x$. However, the transverse cut at $k_x=-2\pi/(5a)$ shows two branches dispersing with opposite velocities and crossing zero energy at $k_y=0$.

\onecolumngrid


\vfill

\end{document}